\documentclass[12pt, a4paper]{article}
\usepackage[a4paper, margin=2.5cm]{geometry}
\usepackage[T1]{fontenc}
\usepackage[utf8]{inputenc}
\usepackage[english]{babel}

\usepackage{amsmath}
\usepackage{amsthm}
\usepackage{amssymb}
\usepackage{enumerate}

\theoremstyle{definition}
\newtheorem{dfn}{Definition}[section]
\newtheorem{rem}[dfn]{Remark}
\newtheorem{ex}[dfn]{Example}
\newtheorem{ass}[dfn]{Assumption}

\theoremstyle{plain}
\newtheorem{cor}[dfn]{Corollary}
\newtheorem{prop}[dfn]{Proposition}
\newtheorem{lem}[dfn]{Lemma}
\newtheorem{thm}[dfn]{Theorem}

\numberwithin{equation}{section}

\begin{document}

\title{Option Pricing under P\'olya Urn Type Processes}

\author{Jir\^o Akahori, Yu Chiba,
Yang Li, and Y\^uki Semba \thanks{E-mail addresses: 
J.~Akahori (\texttt{akahori@se.ritsumei.ac.jp}), 
Y.~Chiba (\texttt{5u9iiiiiii@gmail.com}),
Y.~Li (\texttt{l1248271741@gmail.com}), 
Y.~Semba (\texttt{y.semba.618@gmail.com}).}
\\[3mm]
{\small Department of Mathematical Sciences, College of Science and Engineering,}\\
{\small Ritsumeikan University, 1-1-1 Nojihigashi, Kusatsu, Shiga 525-8577, Japan}}
\date{November, 2026}
\maketitle{}

\begin{abstract}
We study a state-dependent binomial model that internalizes parameter uncertainty and Bayesian learning into the market structure by assuming that the risk-neutral transition probabilities of the stock price are governed by a generalized P\'olya urn scheme. By reducing the recombination and exchangeability conditions to Hausdorff's moment problem, we prove that these conditions hold if and only if the risk-neutral probabilities and the up-factors are given by ratios of moments of two probability measures on $[0,1]$. Consequently, the transition probabilities coincide with Bayesian predictive probabilities, and the normalized stock price is the likelihood ratio between two de Finetti mixtures of Bernoulli laws. This structure yields closed-form pricing formulas, separates the prices of path-dependent claims into a model-free lattice-path count and moments of the mixing measures, and characterizes the trees as the implied binomial trees of Rubinstein that are consistent across all maturities.

Building upon this discrete foundation, we establish the continuous-time scaling limit. As the number of trading dates tends to infinity, the latent variable of the urn becomes an unobservable drift of the driving Brownian motion, and European option prices converge to an explicit generalized Black-Scholes formula involving two mixing measures. The limiting model is a complete local volatility model in which the volatility is the difference between the posterior means of the unknown drift under two priors, the market price of risk is the corresponding difference under the physical and risk-neutral priors, and the stock price is the risk-neutral conditional expectation of an unobservable fundamental value. By Widder's theorem, this class of limiting models is characterized via positive space-time harmonic functions and is rich enough to approximate any implied volatility smile at a single maturity, while containing Takaoka's generalization of the Black-Scholes model as a special case. Finally, we prove functional convergence in the Skorokhod space, ensuring the convergence of path-dependent option prices such as Asian and barrier claims.
\end{abstract}




\section{Introduction}

The Black-Scholes model and its discrete-time counterpart, the Cox-Ross-Rubinstein (CRR) binomial tree \cite{CRR}, assume that the volatility of the stock is constant and known, whereas the implied volatilities observed in option markets exhibit pronounced smiles and skews.
Various extensions have been proposed, including local volatility models \cite{Dupire1994, DermanKani1994}, stochastic volatility models, and models with parameter or model uncertainty (see, e.g., Anderson et al.\ \cite{AHS2003}, Frittelli \cite{Frittelli2000}, Hansen and Sargent \cite{HS2001}, and Shiryaev \cite{Shiryaev}).
In this paper we ask which option pricing models arise when the parameters of a binomial tree are not fixed in advance, but are instead learned dynamically from the observed price moves.
Urn schemes provide the classical probabilistic framework for such reinforcement and learning (see, e.g., Feller \cite{F}).

We generalize the CRR model by assuming that the risk-neutral transition probabilities of the stock price are governed by a generalized P\'olya urn scheme, so that the up- and down-factors depend on the numbers of past up- and down-moves.
Our first main result (Theorem \ref{main1}) provides a complete mathematical characterization of such trees: the recombination condition and the exchangeability of the up-moves hold if and only if the risk-neutral probabilities and the up-factors are given by ratios of moments of two probability measures $\mu_q$ and $\mu_\alpha$ on $[0,1]$.
The proof reduces the corresponding recurrence relations to Hausdorff's moment problem.
As a consequence, the transition probabilities are identical to Bayesian predictive probabilities, and the normalized stock price $S_t/S_0$ is the likelihood ratio between two exchangeable laws---namely the de Finetti mixtures with mixing measures $\mu_\alpha$ and $\mu_q$, which govern the urn under the stock-numeraire measure and under the risk-neutral measure, respectively (Remark \ref{rem:LR}).
This representation acts as the engine of the discrete framework: it yields closed-form expressions for European option prices (Theorems \ref{2.6} and \ref{2.9}), separates the prices of path-dependent claims into a combinatorial lattice-path count and moments of $\mu_q$ and $\mu_\alpha$ (Proposition \ref{prop:factor}), and characterizes the trees as the implied binomial trees that can be consistently extended across all maturities (Proposition \ref{prop:implied}).

Our second main contribution is the continuous-time scaling limit of this randomized tree.
Scaling the mixing variable $x$ around $1/2$ at the rate $O(1/\sqrt{n})$, the latent variable of the urn becomes a random \emph{drift} $\vartheta$ of the driving Brownian motion, and the stock price converges to the likelihood ratio of two Brownian motions with random drifts (Proposition \ref{prop:lattice}).
We prove that the European option prices converge to an explicit generalized Black-Scholes formula (Theorem \ref{thm:limit_price} and Corollary \ref{cor:call}), which is the continuous counterpart of Theorem \ref{2.9}.
The limiting model is a complete diffusion model whose volatility equals the difference between the posterior means of the unknown drift under the two priors (Proposition \ref{prop:SDE}), and it contains Takaoka's complete-market generalization of the Black-Scholes model \cite{Takaoka2006} as a special case.
Introducing the physical measure as a third prior on the same drift, the market price of risk is given by the difference between the posterior means under the physical and the risk-neutral priors (Proposition \ref{prop:MPR}).
Furthermore, the model admits a transparent financial interpretation (Proposition \ref{prop:fundamental}): the drift represents an unobservable fundamental of the firm, the driving process is the flow of information about it, and the stock price is the risk-neutral conditional expectation of the fundamental value, so that volatility is endogenously generated by Bayesian learning.
Symmetric Beta priors---corresponding to the classical P\'olya urn---lead to a Black-Scholes model with a deterministic and decreasing volatility (Proposition \ref{prop:beta}), whereas non-Gaussian priors produce volatility smiles and skews.

Third, we clarify the analytical and functional properties of the limiting class.
We show that the limiting models are local volatility models in the sense of Dupire \cite{Dupire1994} (Proposition \ref{prop:localvol}), and by Widder's theorem they are characterized precisely as those local volatility models whose drift, in the coordinate with unit diffusion coefficient, is the logarithmic derivative of a positive space-time harmonic function (Proposition \ref{prop:widder}).
Although this class is thin as a family of dynamics, every implied volatility smile at a single maturity can be approximated uniformly within it (Proposition \ref{prop:dense}), whereas learning a time-invariant fundamental causes the long-maturity implied volatility to vanish (Proposition \ref{prop:saturation}).
Finally, we strengthen the convergence of terminal distributions to functional convergence of the processes in the Skorokhod space $D([0,T])$ (Theorem \ref{thm:functional}). This guarantees that the prices of path-dependent claims computed on the discrete trees, such as Asian and barrier options, converge to their continuous-time counterparts (Corollaries \ref{cor:pathdep} and \ref{cor:barrier}); in particular, for barrier claims on the lattice, the scaling limit of the discrete reflection formula yields an explicit integral expression.

\subsection*{Related literature}

The implied binomial trees of Rubinstein \cite{Rubinstein1994} are constructed under the assumption that all paths leading to the same terminal node have the same risk-neutral probability, which is the exchangeability of the up-moves; see also Derman and Kani \cite{DermanKani1994} and Jackwerth \cite{Jackwerth1997}.
These trees are built on a fixed horizon, and a finite exchangeable sequence need not be a mixture of i.i.d.\ sequences (Diaconis and Freedman \cite{DiaconisFreedman1980}).
Proposition \ref{prop:implied} identifies the trees of the present paper as those implied trees which extend consistently to all maturities.
While recombining binomial approximations exist for general one-dimensional diffusions (Nelson and Ramaswamy \cite{NelsonRamaswamy1990}), the distinguishing feature of the present trees is not recombination alone, but their exact arbitrage-free martingale structure at every finite step and the combinatorial separation of path probabilities.

The effect of learning on option prices has been studied in equilibrium models, where investors learn about the drift of the fundamentals: see Veronesi \cite{Veronesi1999}, David and Veronesi \cite{DavidVeronesi2000}, and Guidolin and Timmermann \cite{GuidolinTimmermann2003}, who show that learning generates smiles and skews and explains the dynamics of implied volatilities.
In contrast, our approach is based purely on no-arbitrage: the priors on the drift are specified directly under the risk-neutral and the stock-numeraire measures, playing the role of state prices of the fundamental, while the physical measure enters only through a third prior.
The representation of the stock price as a conditional expectation of a fundamental value given an information process is in the spirit of the information-based asset pricing of Brody, Hughston and Macrina \cite{BHM2008}, where the information is revealed at a finite horizon by means of a Brownian bridge.
Finally, the limiting models are related to the construction of driftless diffusions as ratios of solutions of linear parabolic equations by Carr, Laurence and Wang \cite{CLW2006}, to the mixtures of geometric Brownian motions of Takaoka \cite{Takaoka2006, Takaoka2010}, and to the lognormal-mixture local volatility models of Brigo and Mercurio \cite{BrigoMercurio2002}.

\medskip
The remainder of this paper is organized as follows. Section \ref{sec2} formulates the discrete binomial model: Section \ref{sec:2.2} proves the characterization theorem (Theorem \ref{main1}), Section \ref{sec:2.3} derives the European option pricing formulas, and Section \ref{sec:2.4} treats path-dependent claims and implied binomial trees. Section \ref{sec:3} establishes the continuous-time scaling limit: Section \ref{sec:3.1} introduces the scaling, Section \ref{sec:3.2} proves the convergence of option prices, Section \ref{sec:3.3} identifies the limiting continuous-time model and its financial interpretation, Section \ref{sec:3.4} presents concrete examples, Section \ref{sec:3.5} characterizes the class of limiting local volatility models and analyzes the implied volatility, and Section \ref{sec:3.func} establishes functional convergence and applications to path-dependent options (with technical proofs deferred to Appendix \ref{app:proofs}). Section \ref{sec:4} concludes with future directions.

\section{Binomial Model}\label{sec2}
\subsection{Setting}

Let $(\Omega, \mathcal{F},\mathbb{P}) $ be a probability space, and $ (R_{t}, W_{t})_{\{t=0,1,\cdots, T\}} $
be a stochastic process taking values in $\mathbb{Z}_+^2$ such that, for $t=1, 2, \cdots, T $,
\begin{equation}\label{binary}
\mathbb{P} \Big( (R_t,W_t)-(R_{t-1},W_{t-1})=:(\Delta R_t, \Delta W_t)
\in \{(1,0), (0,1)\} \Big) =1,
\end{equation}
where $ T \in \mathbb{N} $ stands for a maturity.

We consider 
the following stock market model 
which is composed of a unique stock security for given $ S_0 > 0$, at times $ t=1, \cdots, T $,
\begin{equation*}
\begin{split}
        S_t &= S_{t-1} u_{R_{t-1}, W_{t-1}} 1_{\{(\Delta R_t, \Delta W_t)= (1,0)\}} \\
    &+ S_{t-1}d_{R_{t-1}, W_{t-1}} 1_{\{(\Delta R_t, \Delta W_t)= (0,1)\}},
\end{split}
\end{equation*}
and a riskless bond 
with zero risk-free rate. 
Since \eqref{binary} is satisfied, this is a model which is 
described 
by a binary tree. Here the up-factor $u$ and down-factor $d$
are given as  
\begin{align}\label{upanddown}
    \begin{aligned}
        & u:\mathbb{Z}_+^2 \ni (r,w)  \mapsto u_{r,w} \in   (1, \infty) \\
        &  d:\mathbb{Z}_+^2 \ni (r,w)  \mapsto d_{r,w} \in   (0, 1), 
    \end{aligned}
\end{align}
and  
satisfy the recombination condition for the binary tree:
\begin{equation}\label{recombination}
u_{r,w}d_{r+1,w}=d_{r,w}u_{r,w+1}, \quad 
(r,w) \in \mathbb{Z}_+^2.
\end{equation}

This market model is complete
and admits no arbitrage by these assumptions, and its unique risk-neutral probability measure $\mathbb{Q}$
is given by 
the following relation:
\begin{align*}
\begin{aligned}
&\mathbb{Q}\Big((R_{t+1},W_{t+1})-(R_t,W_t)=(1,0)\Big|(R_t,W_t)\Big)\\
&=q_{R_t,W_t}
=1-\mathbb{Q}\Big((R_{t+1},W_{t+1})-(R_t,W_t)=(0,1)\Big|(R_t,W_t)\Big), 
\end{aligned}
\end{align*}
where
\begin{equation}\label{risk}
q_{r, w}=\frac{1-d_{r, w}}{u_{r, w}-d_{r, w}}, 
\quad 
(r,w) \in \mathbb{Z}_+^2.
\end{equation}
Our standing assumption 
is the following.
\begin{ass}[Exchangeability]\label{A1}
\begin{equation}\label{q}
q_{r,w}(1-q_{r+1,w})=(1-q_{r,w})q_{r,w+1}, \quad 
(r,w) \in \mathbb{Z}_+^2.
\end{equation}
\end{ass}
The condition makes 
$ (R, W) $ 
a generalized P\'olya urn process.
Note that 
if we put
\begin{equation*}
    q_{r,w} = \frac{r+a}{r+w+a+b}
\end{equation*}
for $ a, b >0 $, which trivially satisfies 
\eqref{q}, 
then $ (R,W) $ is the classical P\'olya urn 
process. 

\subsection{Characterization of Exchangeability}\label{sec:2.2}

We can completely 
characterize 
all 
$ u $ and $ d $ 
that satisfy \eqref{recombination}, \eqref{risk}
and \eqref{q}.
We need the following lemma to begin with.
\begin{lem}
We put 
\begin{equation}\label{4}
\alpha_{r,w}:=u_{r,w}\cdot q_{r,w}, 
\quad (r,w) \in \mathbb{Z}_+^2.
\end{equation}
Then $ \alpha_{r,w} \in (0,1) $ for all $ (r,w) \in \mathbb{Z}_+^2$ and we have 
\begin{equation}\label{alpha}
\alpha_{r,w}(1-\alpha_{r+1,w})=(1-\alpha_{r,w})\alpha_{r,w+1}, 
\quad (r,w) \in \mathbb{Z}_+^2.
\end{equation}
\end{lem}

\begin{proof}
By \eqref{risk}, 
we have
\begin{equation}
1-q_{r,w}=\frac{u_{r,w}-1}{u_{r,w}-d_{r,w}},    
\end{equation}
and therefore, 
we obtain 
\begin{equation*}
\begin{aligned}
1-\alpha_{r,w} &=1-u_{r,w}\cdot q_{r,w}\\          
&=1-u_{r,w} \cdot\frac{1-d_{r,w}}{u_{r,w}-d_{r,w}} \\
&=\frac{d_{r,w}(u_{r,w}-1)}{u_{r,w}-d_{r,w}}\\
                  &=d_{r,w}\cdot (1-q_{r,w}),\quad
        (r,w)\in\mathbb{Z}_+^2,
\end{aligned}
\end{equation*}
which implies $ \alpha_{r,w} \in (0,1) $. 
By combining this equation with \eqref{q} and \eqref{4},
we obtain 
$$
\begin{aligned}
\alpha_{r,w}(1-\alpha_{r+1,w})
&=u_{r,w} q_{r,w}\times d_{r+1,w}(1-q_{r+1,w})\\
&=u_{r,w}d_{r+1,w}(1-q_{r,w})q_{r,w+1}\\
&=d_{r,w}u_{r,w+1}(1-q_{r,w})q_{r,w+1}\\
&=(1-\alpha_{r,w})\alpha_{r,w+1},
\quad (r,w)\in\mathbb{Z}_+^2.
\end{aligned}
$$
This completes the proof.
\end{proof}

Equations \eqref{q} and \eqref{alpha} have 
the same form as a recurrence equation of a double sequence. 
The solution of this recurrence equation is completely 
determined as follows:
\begin{thm}\label{main1}
The double sequences $ q_{r,w} $, $ \alpha_{r,w} $,
$ (r,w) \in \mathbb{Z}_+^2 $ are the solutions of 
(\ref{q}) and (\ref{alpha}) respectively
if and only if
there exist probability measures $\mu_q$ and $\mu_\alpha$ on $[0,1]$ such that $ \mu_q ((0,1)) >0 $, 
$ \mu_\alpha ((0,1))> 0$, 
\begin{equation}\label{q sol}
    q_{r,w}=\frac{\int_{[0,1]} x^{r+1}(1-x)^w\mu_q(dx)}{\int_{[0,1]} x^{r}(1-x)^w\mu_q(dx)},
\end{equation}
and
\begin{equation}\label{alpha sol}
    \alpha_{r,w}=\frac{\int_{[0,1]} x^{r+1}(1-x)^w\mu_\alpha(dx)}{\int_{[0,1]} x^{r}(1-x)^w\mu_\alpha(dx)}.
\end{equation}
\end{thm}

\begin{proof}
It clearly suffices to 
prove for $ q $. 
We first prove the ``if'' part.
Notice that 
\begin{equation*}
\begin{split}
    \int_{[0,1]} x^r (1-x)^w \mu_q (dx)
\geq \int_{(0,1)} x^r (1-x)^w \mu_q (dx) > 0
\end{split}
\end{equation*}
by the assumption 
that 
\begin{equation*}
    \mu_q ((0,1)) >0,
\end{equation*}
and thus we have $ q_{r,w} > 0 $. 
That $ q_{r,w} <1  $
is seen by 
\begin{equation*}
\begin{split}
     & \int_{[0,1]} x^r (1-x)^w \mu_q (dx) -
     \int_{[0,1]} x^{r+1} (1-x)^w \mu_q (dx) \\
     &= \int_{[0,1]} x^r (1-x)^{w+1} \mu_q (dx) >0.
\end{split}
\end{equation*}
To see that $ q $ satisfies 
\eqref{q}, 
we observe that 
\begin{equation}\label{eq:q.int1}
  	\begin{split}
    1 - q_{r+1, w} 
    = & \frac{
    \int_{[0,1]} x^{r+1} (1 - x)^{w} \mu_q(dx)
	- \int_{[0,1]} x^{r+2} (1 - x)^{w} \mu_q(dx)
	}{
	\int_{[0,1]} x^{r+1} (1 - x)^{w} \mu_q(dx)
	} \\
    = & \frac{
    \int_{[0,1]} x^{r+1} (1 - x)^{w+1} \mu_q(dx)
	}{
	\int_{[0,1]} x^{r+1} (1 - x)^{w} \mu_q(dx)
	}, 
    \end{split}
  \end{equation}
and we also have
\begin{equation}\label{eq:q.int2}
    \begin{split}
    1 - q_{r, w} 
    = & \frac{
    \int_{[0,1]} x^{r} (1 - x)^{w} \mu_q(dx)
	- \int_{[0,1]} x^{r+1} (1 - x)^{w} \mu_q(dx)
	}{
	\int_{[0,1]} x^{r} (1 - x)^{w} \mu_q(dx)
	}  \\
    = & \frac{
    \int_{[0,1]} x^{r} (1 - x)^{w+1} \mu_q(dx)
	}{
	\int_{[0,1]} x^{r} (1 - x)^{w} \mu_q(dx)
	}.
    \end{split}
  \end{equation}
By combining \eqref{eq:q.int1} with \eqref{eq:q.int2}, 
we obtain 
\begin{equation*}
  	\begin{split}
 	& q_{r,w} \cdot (1 - q_{r+1,w}) - (1 - q_{r,w}) \cdot q_{r,w+1} \\
    = & \frac{
	\int_{[0,1]} x^{r+1} (1 - x)^{w} \mu_q(dx)
	}{
	\int_{[0,1]} x^{r} (1 - x)^{w} \mu_q(dx)
	}
    \times \frac{
    \int_{[0,1]} x^{r+1} (1 - x)^{w+1} \mu_q(dx)
	}{
	\int_{[0,1]} x^{r+1} (1 - x)^{w} \mu_q(dx)
	} \\
    &- \frac{
    \int_{[0,1]} x^{r} (1 - x)^{w+1} \mu_q(dx)
	}{
	\int_{[0,1]} x^{r} (1 - x)^{w} \mu_q(dx)
	} \times
    \frac{
	\int_{[0,1]} x^{r+1} (1 - x)^{w+1} \mu_q(dx)
	}{
	\int_{[0,1]} x^{r} (1 - x)^{w+1} \mu_q(dx)
	}\\
    = & \frac{
    \int_{[0,1]} x^{r+1} (1 - x)^{w} \mu_q(dx)
    }{
    \int_{[0,1]} x^{r+1} (1 - x)^{w} \mu_q(dx)
    } - \frac{
    \int_{[0,1]} x^{r} (1 - x)^{w+1} \mu_q(dx)
    }{
    \int_{[0,1]} x^{r} (1 - x)^{w+1} \mu_q(dx)
    }\\
    = & 0.
	\end{split}
	\end{equation*}
Thus the proof of the ``if'' part is done. 

Next we prove the ``only if'' part. 
Suppose that $ q $ is a 
solution to \eqref{q}.
Define a sequence $ \{ Q_r \}_{r=0}^\infty $ by 
$ Q_0 =1 $ and 
\begin{equation}\label{relation-1}
 Q_r : = q_{r-1, 0} \cdots q_{0, 0} \in (0,1), \quad r \geq 1.
\end{equation}
We will show that 
the sequence 
is completely monotonic,
that is, 
\begin{equation}\label{common}
    (-1)^k (\Delta^k Q)_n \geq 0, \quad  n, k \geq 0,
\end{equation}
where $ \Delta $ is the difference operator defined by
\begin{equation*}
    (\Delta m)_n = m_{n+1} - m_n, \quad n \geq 0,
\end{equation*}
for a sequence $ \{ m_n\}_{n=0}^\infty  $.

Once \eqref{common}
is established, 
by Hausdorff's theorem
(Theorem \ref{HTh} below), 
we can find a probability measure 
$ \mu $ on $ [0,1] $
such that 
\begin{equation*}
 Q_r = \int_{[0,1]} x^{r}
 \mu (dx), \quad r \geq 0. 
\end{equation*}
Then, 
by \eqref{relation-1}, 
we have that 
    \begin{equation*}
    \begin{split}
     q_{0, 0} = Q_1 
     = & \int_{[0,1]} x \mu(dx) \\
     = & \frac{\int_{[0,1]} x^{0+1} (1-x)^0 \mu(dx)}{
     \int_{[0,1]} x^0 (1-x)^0 \mu(dx)},
    \end{split}
    \end{equation*}
and 
\begin{equation*}
    q_{r, 0} = \frac{Q_{r+1}}{Q_r} = 
    \frac{\int_{[0,1]} x^{r+1} (1-x)^0 \mu(dx)}{
     \int_{[0,1]} x^r (1-x)^0 \mu(dx)}.
\end{equation*}
Further, by \eqref{q}, 
we have the following:
\begin{equation*}
\begin{split}
q_{r, 1} =& \frac{q_{r, 0}(1-q_{r+1, 0})}{(1-q_{r, 0})} \\
= & \frac{\int_{[0,1]} x^{r+1} (1-x)^1 \mu(dx)}{
\int_{[0,1]} x^r (1-x)^1 \mu(dx)}. 
\end{split}
\end{equation*}
We can then inductively prove that 
\begin{equation}\label{qrk}
    q_{r,k} =
    \frac{
    \int_{[0,1]} x^{r+1} (1 - x)^{k} \mu(dx)
    }{
    \int_{[0,1]} x^{r} (1 - x)^{k} \mu(dx)}.
\end{equation} 
Using the exchangeability condition \eqref{q},
\begin{equation*}
\begin{split}
 q_{r, k+1} =& \frac{q_{r, k}(1-q_{r+1, k})}{
     (1-q_{r, k})} \\
 = & \frac{\int_{[0,1]} x^{r+1} (1-x)^{k+1} \mu(dx)}{
\int_{[0,1]} x^r (1-x)^{k+1} \mu(dx)}. 
\end{split}
\end{equation*}
Then, it remains to prove 
\eqref{common}. 
By using \eqref{q} again, we have 
\begin{equation}\label{11}
\begin{split}
    q_{r,w} 
    &= \frac{q_{r,w-1}(1-q_{r+1,w-1})}{1-q_{r,w-1}}.
    \end{split}
    \end{equation}
Here, if we can prove that the right-hand side of \eqref{11} is equal to 
\begin{equation}\label{12}
\begin{split}
    \frac{(-1)^w(\Delta^wQ)_{r+1}}{(-1)^w(\Delta^w Q)_r},
\end{split}
\end{equation}
we can deduce \eqref{common} from $ q_{r,w} > 0 $ and the base case below.

We show that equation \eqref{11} is equal to \eqref{12} by induction.
For $w=1$,
$$
q_{r,1}=\frac{q_{r,0}(1-q_{r+1,0})}{1-q_{r,0}}
=\frac{(-1)(\Delta Q)_{r+1}}{(-1)(\Delta Q)_r},
$$ 
which holds.
Suppose that for $w=n$,
$$q_{r,n}= \frac{(-1)^n(\Delta ^n Q)_{r+1}}{(-1)^n(\Delta^n Q)_r}$$
holds for all $r$.
Then for $w=n+1$,
\begin{equation*}
\begin{split}
q_{r,n+1} &=\frac{q_{r,n}(1-q_{r+1,n})}{1-q_{r,n}} \\
&= \frac{\frac{(-1)^n(\Delta ^n Q)_{r+1}}{(-1)^n(\Delta^n Q)_r}\left(1-\frac{(-1)^n(\Delta ^n Q)_{r+2}}{(-1)^n(\Delta^n Q)_{r+1}}\right)}{1-\frac{(-1)^n(\Delta ^n Q)_{r+1}}{(-1)^n(\Delta^n Q)_r}} \\
&= \frac{(-1)^n(\Delta^n Q)_{r+1}((-1)^n(\Delta^n Q)_{r+1}-(-1)^n(\Delta^n Q)_{r+2})}{((-1)^n(\Delta^nQ)_r-(-1)^n(\Delta^n Q)_{r+1})(-1)^n(\Delta^nQ)_{r+1}} \\
&= \frac{(\Delta^nQ)_{r+1}-(\Delta^nQ)_{r+2}}{(\Delta^nQ)_r-(\Delta^nQ)_{r+1}} \\
&= \frac{(-1)^{n+1}(\Delta ^{n+1} Q)_{r+1}}{(-1)^{n+1}(\Delta^{n+1} Q)_r}.
\end{split}
\end{equation*}
Hence we obtain the claim.

We next prove
    \begin{equation}
    (-1)^w(\Delta^w Q)_0>0, \quad w=0,1,2,\cdots 
\end{equation}
by induction, where 
$ Q_k=\prod^{k-1}_{j=0} q_{j,0}.
$
In the case $w=0 $, we easily see
\begin{equation*}
   Q_0=1>0. 
\end{equation*}
Assume that $(-1)^n(\Delta^n Q)_0>0$ holds.
Then, we obtain  
    \begin{equation}\label{thm proof}
\begin{split}
     (-1)^{n+1}(\Delta^{n+1} Q)_0
    &=(-1)^{n+1}(\Delta(\Delta^n Q))_0 \\
    &=(-1)^{n+1}((\Delta^n Q)_1-(\Delta^n Q)_0) \\
    &=(-1)^{n+1}(\Delta^n Q)_1- (-1)^{n+1}(\Delta^n Q)_0 \\
    &=(-1)^{n+1}(\Delta^n Q)_1 +(-1)^{n}(\Delta^n Q)_0 \\
    &=(-1)^{n}(\Delta^n Q)_0 \left( \frac{(-1)^{n+1}(\Delta^n Q)_1}{(-1)^{n}(\Delta^n Q)_0}+1\right) \\
    &=(-1)^{n}(\Delta^n Q)_0 (1-q_{0,n}). 
\end{split}
\end{equation}
By noting $(-1)^{n}(\Delta^n Q)_0>0$ and $(1-q_{0,n})>0$, 
one has \eqref{thm proof} $>0$, which completes the proof.
\end{proof}

\begin{thm}{\rm (Hausdorff, 1921)}\label{HTh}
A non-negative sequence $\{Q_r\}_{r=0}^\infty$ satisfies
\begin{equation*}
\begin{split}
    Q_r = \int_{[0,1]} x^r \mu(dx) ,\quad  r=0,1,2,\cdots
\end{split}
    \end{equation*}
    for some probability measure $\mu$ 
on the closed interval $[0,1]$ if and only if
the sequence $\{Q_r\}_{r=0}^\infty$ is completely monotone with $Q_0=1$.
\end{thm}

\begin{rem}\label{rem:definetti}
It is worth noting the connection between Theorem \ref{main1} and de Finetti's representation theorem. The standard de Finetti theorem (see Aldous \cite{Aldous1985} for a comprehensive review) starts with the global assumption of infinite exchangeability to deduce the existence of the mixing measure $\mu$. 
In contrast, our theorem takes the opposite direction: we start from the purely local exchangeability condition of Assumption \ref{A1} on the binomial lattice. By algebraically solving the double recurrence relation, we proved that this local condition inherently forces the predictive probabilities to be completely monotonic, which is then resolved by Hausdorff's moment problem (for extensive treatments of the classical moment problems, see Akhiezer \cite{Akhiezer} and Shohat and Tamarkin \cite{ShohatTamarkin}). 
Thus, Theorem \ref{main1} shows that every recombining binomial tree satisfying Assumption \ref{A1} is equivalent to a generalized P\'olya urn governed by a latent random variable.
\end{rem}

\subsection{Option Price and Stock Process}\label{sec:2.3}

\subsubsection{Generalized Option Price}

\begin{thm}\label{2.6}
The price $ \pi (F) $ of an option with payoff $ F (R_T-R_0) $ for each $F:\mathbb{Z}_+ \to \mathbb{R}$ 
at maturity $ T $ is given by
\begin{equation}\label{Roption}
\pi (F) = \int_{[0,1]} 
\sum_{k=0}^{T} {F(k)}\binom{T}{k} x^k(1-x)^{T-k}
\hat{\mu}_{q}(dx), 
\end{equation}
where 
\begin{equation*}
    \hat{\mu}_q(dx) := \frac{x^{R_0}(1-x)^{W_0}
    \mu_q(dx)}{\int_{[0,1]} x^{R_0} (1-x)^{W_0} \mu_q(dx)}.
\end{equation*}
\end{thm}

\begin{proof}
By applying the fundamental theorem of asset pricing,
$\pi (F)$ is equal to the expectation of $ F(R_T-R_0) $ under the risk-neutral measure $ \mathbb{Q} $.
Then we have
\begin{equation}\label{piF}
    \begin{split}
    \pi (F)&= \mathbb{E}^\mathbb{Q} [F(R_T-R_0)] \\
    &= \sum_{k=0}^T F(k) \mathbb{Q} (R_T-R_0= k|R_0,W_0)\\
    &= \sum_{k=0}^T F(k) \mathbb{Q} \left(\sum_{t=1}^T 
    \Delta R_t = k\,\middle|\,R_0,W_0\right).
    \end{split}
\end{equation}
By using the exchangeability of Assumption \ref{A1},
for any permutation $ \sigma \in \mathfrak{S}_T $,
it holds that
\begin{equation}\label{exchanging}
\begin{split}
&  \mathbb{Q} (\Delta R_{\sigma(1)}=1, \cdots,
    \Delta R_{\sigma(k)} =1, \Delta R_{\sigma (k+1)} = 0, \cdots, \Delta R_{\sigma (T)} = 0|R_0,W_0) \\
& = \mathbb{Q} (\Delta R_{1}=1, \cdots,
    \Delta R_{k} =1, \Delta R_{k+1} = 0, \cdots, \Delta R_{T} = 0|R_0,W_0) \\
&=
\prod_{i=0}^{k-1} q_{R_0+i,W_0} \prod_{j=0}^{T-k-1}
(1-q_{R_0+k,W_0+j}).
    \end{split}
\end{equation}
By substituting \eqref{q sol}, we see that 
\begin{align}\label{prodq}
    \begin{aligned}
        \prod_{i=0}^{k-1} q_{R_0+i,W_0} 
        &= \prod_{i=0}^{k-1} \frac{\int_{[0,1]} x^{R_0+i+1}(1-x)^{W_0} \mu_q(dx)}{\int_{[0,1]} x^{R_0 +i} (1-x)^{W_0} \mu_q(dx)} \\
        &= \frac{\int_{[0,1]} x^{R_0+k}(1-x)^{W_0} \mu_q(dx)}{\int_{[0,1]} x^{R_0} (1-x)^{W_0} \mu_q(dx)},
    \end{aligned}
\end{align}
and 
\begin{align}\label{prod1-q}
    \begin{aligned}
     &   \prod_{j=0}^{T-k-1}
(1-q_{R_0+k,W_0+j}) \\
&= \prod_{j=0}^{T-k-1}
\left( 1-\frac{\int_{[0,1]} x^{R_0+k+1}(1-x)^{W_0+j}\mu_q(dx)}{\int_{[0,1]} x^{R_0+k} (1-x)^{W_0+j}\mu_q(dx)} \right) \\
& = \prod_{j=0}^{T-k-1}
\frac{\int_{[0,1]} x^{R_0+k}(1-x)^{W_0+j+1}\mu_q(dx)}{\int_{[0,1]} x^{R_0+k} (1-x)^{W_0+j}\mu_q(dx)} \\
&= \frac{\int_{[0,1]} x^{R_0+k}(1-x)^{W_0+T-k}\mu_q(dx)}{\int_{[0,1]} x^{R_0+k} (1-x)^{W_0}\mu_q(dx)}.
    \end{aligned}
\end{align}
By combining 
\eqref{exchanging}, 
\eqref{prodq} and \eqref{prod1-q},
we obtain 
\begin{equation}\label{binary-int}
\begin{split}
& \mathbb{Q} \left(\sum_{t=1}^T 
    \Delta R_t = k\,\middle|\,R_0,W_0\right) = \int_{[0,1]}
\binom{T}{k}
x^{k} (1-x)^{T-k}  {\hat{\mu}_q(dx)}.
    \end{split}
\end{equation}
Substituting \eqref{binary-int}
into \eqref{piF}, 
we obtain \eqref{Roption}.
\end{proof}

\subsubsection{Stock Price Process}

\begin{thm}\label{2.7}
The stock price process $(S_t)_{0 \leq t \leq T}$ is given by 
\begin{equation*}
    S_t = s {( R_t, W_t )},
\end{equation*}
where 
$ s : \mathbb{Z}_+^2 \to \mathbb{R}_{>0}$
is given by 
\begin{equation*}
    s ({r,w}) := c  \frac{\int_{[0,1]} x^{r}(1-x)^{w}\mu_{\alpha}(dx)}{\int_{[0,1]} x^{r}(1-x)^{w}\mu_{q}(dx)}, 
\end{equation*}
for a constant $ c > 0 $, where $(r,w)$ is an element of $\mathbb{Z}_+^2$.
By using $ S_0 $, we obtain 
\begin{equation}\label{stockprice-1}
s({R_t,W_t})=S_{0} \frac{\int_{[0,1]} x^{R_0}(1-x)^{W_0}\mu_{q}(dx)}{\int_{[0,1]} x^{R_0}(1-x)^{W_0}\mu_{\alpha}(dx)} \frac{\int_{[0,1]} x^{R_t}(1-x)^{W_t}\mu_{\alpha}(dx)}{\int_{[0,1]} x^{R_t}(1-x)^{W_t}\mu_{q}(dx)}.
\end{equation}
\end{thm}
\begin{proof}
We first note that,
by the recombination condition \eqref{recombination}, 
we have 
\begin{align}\label{stockp}
    \begin{aligned}
        S_t = S_0 u_{R_0,W_0} \cdots u_{R_t-1,W_0} d_{R_t,W_0} \cdots d_{R_t,W_t-1}.
    \end{aligned}
\end{align}
By \eqref{4}, \eqref{q sol}, and \eqref{alpha sol}, 
we have
\begin{equation}\label{ups}
\begin{aligned}
    &u_{R_0,W_0} u_{R_0+1,W_0}\cdots u_{R_0+(R_t-R_0)-1,W_0} \\
    &=\frac{\int_{[0,1]} x^{R_0}(1-x)^{W_0}\mu_q(dx)}{\int_{[0,1]} x^{R_0}(1-x)^{W_0}\mu_\alpha(dx)}
    \frac{\int_{[0,1]} x^{R_t}(1-x)^{W_0}\mu_\alpha(dx)}{\int_{[0,1]} x^{R_t}(1-x)^{W_0}\mu_q(dx)}.
\end{aligned}
\end{equation}
On the other hand,
since 
\begin{equation*}
\begin{split}
d_{r,w} &= \frac{1-\alpha_{r,w}}{1-q_{r,w}}
        \\
        &=  \frac
    {\int_{[0,1]} x^{r}(1-x)^{w}\mu_\alpha(dx)-\int_{[0,1]} x^{r+1}(1-x)^{w}\mu_\alpha(dx)}
    {\int_{[0,1]} x^{r}(1-x)^{w}\mu_q(dx)-
    \int_{[0,1]} x^{r+1}(1-x)^{w}\mu_q(dx)}\\
    &\hspace{1cm}\times 
    \frac{\int_{[0,1]} x^{r}(1-x)^{w}\mu_q(dx)}{\int_{[0,1]} x^{r}(1-x)^{w}\mu_\alpha(dx)}  \\  
    &=  \frac{\int_{[0,1]} x^{r}(1-x)^{w+1}\mu_\alpha(dx)}{\int_{[0,1]} x^{r}(1-x)^{w+1}\mu_q(dx)}
    \frac{\int_{[0,1]} x^{r}(1-x)^{w}\mu_q(dx)}{\int_{[0,1]} x^{r}(1-x)^{w}\mu_\alpha(dx)},     
\end{split}
\end{equation*}
we have 
\begin{equation}\label{downs}
\begin{aligned}
    &d_{R_t,W_0} d_{R_t,W_0+1}\cdots d_{R_t,W_0+(W_t-W_0)-1} \\
    &= \frac{\int_{[0,1]} x^{R_t}(1-x)^{W_0}\mu_q(dx)}{\int_{[0,1]} x^{R_t}(1-x)^{W_0}\mu_\alpha(dx)}
    \frac{\int_{[0,1]} x^{R_t}(1-x)^{W_t}\mu_\alpha(dx)}{\int_{[0,1]} x^{R_t}(1-x)^{W_t}\mu_q(dx)}.
\end{aligned}
\end{equation}
Substituting \eqref{ups} and \eqref{downs} into \eqref{stockp}, we obtain
\begin{equation*}
\begin{split}
    S_t &=S_0  
    \frac{\int_{[0,1]} x^{R_0}(1-x)^{W_0}\mu_q(dx)}{\int_{[0,1]} x^{R_0}(1-x)^{W_0}\mu_\alpha(dx)} 
    \frac{\int_{[0,1]} x^{R_t}(1-x)^{W_t}\mu_\alpha(dx)}{\int_{[0,1]} x^{R_t}(1-x)^{W_t}\mu_q(dx)}.
\end{split}
\end{equation*}
This completes the proof. 
\end{proof}

\subsubsection{Call Option Price}
Suppose that a call option is given by a payoff function $ (S_T-K)_+ = (s(R_T, W_T)-K)_+ $.
Then the option price 
\begin{align*}
    \begin{aligned}
    \pi_K := \mathbb{E}^{\mathbb{Q}} 
    [(S_T-K)_+]
    \end{aligned}
\end{align*}
has a specific expression.

\begin{lem}\label{lem:Qalpha}
Define a probability measure $\mathbb{Q}^{\alpha}$ on $ ( \Omega , \mathcal{F} ) $ by 
\begin{equation*}
    \frac{ d \mathbb{Q}^\alpha }{ d \mathbb{Q} } \Big|_{ \mathcal{F}_t
    } = \frac{S_t}{S_0}. 
\end{equation*}
Then for all $k$, 
\begin{equation}\label{equary}
    \mathbb{Q}^\alpha (S_T= s(R_0+k,W_0+T-k)) = \int _{[0,1]} \binom{T}{k} x^k(1-x)^{T-k} \hat{\mu}_\alpha(dx), 
\end{equation}
where
\begin{equation}\label{muhatalpha}
\hat{\mu}_\alpha(dx) := \frac{ x^{R_0}(1-x)^{W_0} \mu_\alpha(dx)}{ \int_{[0,1]} x^{R_0}(1-x)^{W_0} \mu_\alpha(dx)}.
\end{equation}
\end{lem}

\begin{proof}
By noting the equality 
\begin{equation}
    \prod ^{k-1}_{i=0} q_{R_0+i, W_0} \prod ^{T-k-1}_{j=0} (1-q_{R_T, W_0+j}) = \frac{ \int_{[0,1]} x ^{R_T}(1-x)^{W_T}\mu_q(dx)}{\int_{[0,1]} x^{R_0} (1-x)^{W_0} \mu_q(dx)},
\end{equation}
we obtain 
    \begin{align*}
    \begin{aligned}
      & \mathbb{Q}^\alpha (S_T= s(R_0+k,W_0+T-k)) \\
&= \frac{s(R_0+k,W_0+T-k)}{S_0}
\cdot \mathbb{Q}(S_T= s(R_0+k,W_0+T-k)) \\
       &= \int_{[0,1]}\binom{T}{k} x^k(1-x)^{T-k} \hat{\mu}_{\alpha}(dx).
    \end{aligned}
    \end{align*}
\end{proof}

\begin{thm}\label{2.9}
We have 
\begin{equation*}
\begin{split}
        \pi_K &= S_0 \mathbb{Q}^\alpha (S_T > K)
        - K \mathbb{Q} (S_T > K) \\
        &= S_0 \int_{[0,1]} \sum_{k:s(R_0+k,W_0+T-k)>K}  \binom{T}{k} 
x^k(1-x)^{T-k}
\hat{\mu}_{\alpha}
(dx) \\
& \qquad - K \int_{[0,1]} \sum_{k:s(R_0+k,W_0+T-k)>K}
\binom{T}{k}  x^k(1-x)^{T-k}
\hat{\mu}_q
(dx).
\end{split}
\end{equation*}
\end{thm}

\begin{proof}
Let us observe first that  
\begin{equation*}
\begin{split}
    & \mathbb{E}^{\mathbb{Q}}[(S_T-K)_+] \\
    &= \mathbb{E}^{\mathbb{Q}}[\textbf{1}_{\{S_T>K\}}S_T] -K \mathbb{Q}(S_T>K)  \\
    &= \sum_{k:s(R_0+k,W_0+T-k)>K} s(R_0+k,W_0+T-k) \mathbb{Q}( R_T=k+R_0 , W_T = T-k+W_0 | R_0 , W_0 ) \\
   &\hspace{1cm} -  K \sum_{k:s(R_0+k,W_0+T-k)>K} \mathbb{Q}( R_T=k+R_0 , W_T = T-k+W_0 | R_0 , W_0 )\\
    &= \sum_{k:s(R_0+k,W_0+T-k)>K} S_0 \frac{\int_{[0,1]} x^{R_0}(1-x)^{W_0}\mu_q(dx)}{\int_{[0,1]} x ^{R_0}(1-x)^{W_0}\mu_{\alpha}(dx)}
    \frac{\int_{[0,1]} x^{ R_0+k }(1-x)^{W_0+T-k}\mu_\alpha(dx)}{\int_{[0,1]} x ^{ R_0+k } (1-x)^{W_0+T-k} \mu_q(dx)} \\
&\hspace{1cm}\times  \binom{T}{k} 
    \prod ^{k-1}_{i=0} q_{R_0+i, W_0} \prod ^{T-k-1}_{j=0} (1-q _{R_0+k, W_0+j}) \\
    &\hspace{1cm} - 
    K \mathbb{Q} (S_T>K).
\end{split}
\end{equation*}
Then 
we have 
\begin{equation}
\begin{split}
& \mathbb{E}^{\mathbb{Q}}[\textbf{1}_{\{S_T>K\}}S_T] \\
&= \sum_{k:s(R_0+k,W_0+T-k)>K} \binom{T}{k} 
S_0 \frac{ \int_{[0,1]} x^{R_0+k} (1-x)^{W_0 + T-k}\mu_\alpha (dx)}{ \int_{[0,1]} x^{R_0} (1-x)^{W_0} \mu_\alpha(dx) } \\
&= \int_{[0,1]} S_0 \sum_{k:s(R_0+k,W_0+T-k)>K} \binom{T}{k} 
x^k (1-x)^{T-k} \hat{\mu}_{\alpha}(dx) \\
&= S_0 \mathbb{Q}^\alpha(S_T>K).
\end{split}
\end{equation}
Here, the second equality is due to the definition of $ \hat{\mu}_\alpha $ in \eqref{muhatalpha}, and 
the last one is from 
\eqref{equary}. 
\end{proof}

\begin{rem}\label{rem:LR}
By using the probability measures $ \hat{\mu}_q$ and $ \hat{\mu}_\alpha $, 
the stock price 
\eqref{stockprice-1} can be rewritten as
\begin{align}\label{stockprice-2}
    \begin{aligned}
        s({R_t,W_t})=S_{0} \frac{\int_{[0,1]} x^{R_t-R_0}(1-x)^{W_t-W_0}\hat{\mu}_{\alpha}(dx)}{\int_{[0,1]} x^{R_t-R_0}(1-x)^{W_t-W_0}\hat{\mu}_{q}(dx)}.
    \end{aligned}
\end{align}
This formula admits a probabilistic reading. 
Under $\mathbb{Q}^\alpha$ of Lemma \ref{lem:Qalpha}, the one-step transition probabilities are 
$\mathbb{Q}^\alpha(\Delta R_{t+1}=1\,|\,\mathcal{F}_t)=\mathbb{E}^{\mathbb{Q}}[(S_{t+1}/S_t)1_{\{\Delta R_{t+1}=1\}}\,|\,\mathcal{F}_t]=u_{R_t,W_t}q_{R_t,W_t}=\alpha_{R_t,W_t}$, 
and the computation \eqref{prodq}--\eqref{prod1-q}, applied to $q$ and to $\alpha$, shows that for every $(\epsilon_1,\dots,\epsilon_t)\in\{0,1\}^t$ with $k=\sum_i\epsilon_i$,
\begin{equation}\label{eq:pathprob}
\begin{split}
\mathbb{Q}(\Delta R_1=\epsilon_1,\dots,\Delta R_t=\epsilon_t\,|\,R_0,W_0)&=\int_{[0,1]}x^k(1-x)^{t-k}\hat\mu_q(dx),\\
\mathbb{Q}^\alpha(\Delta R_1=\epsilon_1,\dots,\Delta R_t=\epsilon_t\,|\,R_0,W_0)&=\int_{[0,1]}x^k(1-x)^{t-k}\hat\mu_\alpha(dx).
\end{split}
\end{equation}
Namely, the increments $(\Delta R_t)$ are exchangeable both under $\mathbb{Q}$ and under the stock-numeraire measure $\mathbb{Q}^\alpha$, with de Finetti measures $\hat\mu_q$ and $\hat\mu_\alpha$ and predictive probabilities $q_{r,w}$ and $\alpha_{r,w}$, respectively, and \eqref{stockprice-2} says that 
\begin{equation}\label{eq:LR}
\frac{S_t}{S_0}=\frac{d\mathbb{Q}^\alpha}{d\mathbb{Q}}\Big|_{\mathcal{F}_t}
\end{equation}
is the likelihood ratio between two de Finetti mixtures of Bernoulli laws. 
\end{rem}

\begin{rem}\label{rem:ordering}
Since $u_{r,w}=\alpha_{r,w}/q_{r,w}$ and $d_{r,w}=(1-\alpha_{r,w})/(1-q_{r,w})$, the condition \eqref{upanddown} is equivalent to
$\alpha_{r,w}>q_{r,w}$ for all $(r,w)$, i.e., the predictive probability of an up-move under $\mathbb{Q}^\alpha$ exceeds the one under $\mathbb{Q}$ at every node.
A sufficient condition is that $\mu_\alpha\neq\mu_q$ and $\mu_\alpha$ dominates $\mu_q$ in the likelihood-ratio order (for instance, $d\mu_\alpha/d\mu_q$ exists and is non-decreasing), since this order is preserved when both measures are multiplied by the common function $x^r(1-x)^w$ and normalized.
\end{rem}

\subsection{Path-dependent claims and implied binomial trees}\label{sec:2.4}

In this subsection we assume $R_0=W_0=0$ for simplicity; the general case is obtained by replacing $\mu_q$ and $\mu_\alpha$ by $\hat\mu_q$ and $\hat\mu_\alpha$.
For $\epsilon=(\epsilon_1,\dots,\epsilon_T)\in\{0,1\}^T$ we write $|\epsilon|:=\sum_{t=1}^T\epsilon_t$.

\begin{prop}\label{prop:factor}
Let $\Phi:\{0,1\}^T\to\mathbb{R}$, and put $N_\Phi(k):=\sum_{|\epsilon|=k}\Phi(\epsilon)$ for $k=0,1,\dots,T$. Then
\begin{equation}\label{eq:factor}
\begin{split}
\mathbb{E}^{\mathbb{Q}}\big[\Phi(\Delta R_1,\dots,\Delta R_T)\big]&=\sum_{k=0}^TN_\Phi(k)\int_{[0,1]}x^k(1-x)^{T-k}\mu_q(dx),\\
\mathbb{E}^{\mathbb{Q}}\big[S_T\,\Phi(\Delta R_1,\dots,\Delta R_T)\big]&=S_0\sum_{k=0}^TN_\Phi(k)\int_{[0,1]}x^k(1-x)^{T-k}\mu_\alpha(dx).
\end{split}
\end{equation}
\end{prop}

\begin{proof}
The first identity follows from \eqref{eq:pathprob} by summing over the paths with $|\epsilon|=k$. The second one follows in the same way from $\mathbb{E}^{\mathbb{Q}}[S_T\Phi]=S_0\mathbb{E}^{\mathbb{Q}^\alpha}[\Phi]$ and \eqref{eq:pathprob}.
\end{proof}

The price of a path-dependent claim thus separates into the combinatorial factor $N_\Phi$, which does not depend on the model, and the moments of the mixing measures, which do not depend on the claim.
In particular, once $N_\Phi$ has been computed, the price can be evaluated for any pair $(\mu_q,\mu_\alpha)$ without recomputing the tree, which is useful in calibration.
Moreover, a path of the tree can be sampled exactly by drawing $x$ from $\mu_q$ and then i.i.d.\ Bernoulli variables with parameter $x$.

\begin{ex}\label{ex:barrier}
Let $b\in\mathbb{N}$ and let $\Phi(\epsilon)=F(|\epsilon|)\,1_{\{\max_{t\le T}(R_t-W_t)<b\}}$, i.e., a claim which is knocked out when the lattice variable $R_t-W_t$ reaches the level $b$.
By the reflection principle, the number of lattice paths with $k$ up-moves which never reach $b$ is $\binom{T}{k}-\binom{T}{k-b}$ if $2k-T<b$ and $0$ otherwise, where $\binom{T}{j}:=0$ for $j<0$. Hence
\begin{equation*}
\mathbb{E}^{\mathbb{Q}}[\Phi]=\sum_{0\le k<(T+b)/2}F(k)\left(\binom{T}{k}-\binom{T}{k-b}\right)\int_{[0,1]}x^k(1-x)^{T-k}\mu_q(dx).
\end{equation*}
In the scaling limit of Section \ref{sec:3}, this formula converges to an explicit integral (Corollary \ref{cor:barrier}).
For a barrier on the stock price, the corresponding boundary on the lattice is not straight in general, and $N_\Phi$ has to be computed by counting lattice paths; the separation \eqref{eq:factor} still holds.
\end{ex}

The property behind Proposition \ref{prop:factor}, namely that all paths leading to the same terminal node have the same risk-neutral probability, is exactly the assumption of the implied binomial trees of Rubinstein \cite{Rubinstein1994}.
An implied binomial tree is constructed on a fixed horizon $N$, and an exchangeable sequence of finite length need not be a mixture of i.i.d.\ sequences (see Diaconis and Freedman \cite{DiaconisFreedman1980}).
Hence such a tree cannot be extended to longer maturities in general.
The following proposition characterizes the implied binomial trees which can be extended to all maturities; these are exactly the restrictions of the trees of Theorem \ref{main1}.

\begin{prop}\label{prop:implied}
Let $N\in\mathbb{N}$, and let $u_{r,w}$, $d_{r,w}$, $r+w\le N-1$, satisfy \eqref{upanddown}, \eqref{recombination} for $r+w\le N-2$, and \eqref{q} for $r+w\le N-2$, where $q_{r,w}$ is given by \eqref{risk}.
Put $p_k:=\mathbb{Q}(R_N=k)$ and $s_k:=s(k,N-k)$, $k=0,1,\dots,N$.
Then the following are equivalent:
\begin{enumerate}[(i)]
\item there exist $u_{r,w}$ and $d_{r,w}$ for $r+w\ge N$ such that the extended functions satisfy \eqref{upanddown}, \eqref{recombination} and \eqref{q} on $\mathbb{Z}_+^2$;
\item there exist probability measures $\mu_q$ and $\mu_\alpha$ on $[0,1]$ with $\mu_q((0,1))>0$ and $\mu_\alpha((0,1))>0$ such that, for $k=0,1,\dots,N$,
\begin{equation}\label{eq:truncated}
\begin{split}
p_k&=\binom{N}{k}\int_{[0,1]}x^k(1-x)^{N-k}\mu_q(dx),\\
\frac{s_kp_k}{S_0}&=\binom{N}{k}\int_{[0,1]}x^k(1-x)^{N-k}\mu_\alpha(dx),
\end{split}
\end{equation}
and such that the moment ratios \eqref{q sol} and \eqref{alpha sol} satisfy $\alpha_{r,w}>q_{r,w}$ for all $(r,w)$ with $r+w\ge N$.
\end{enumerate}
\end{prop}

\begin{proof}
(i)$\Rightarrow$(ii): By Theorem \ref{main1} the extended tree is given by some $\mu_q$ and $\mu_\alpha$, and \eqref{eq:truncated} follows from \eqref{eq:pathprob}, while $\alpha_{r,w}>q_{r,w}$ is \eqref{upanddown} (Remark \ref{rem:ordering}).
(ii)$\Rightarrow$(i): By the exchangeability assumption \eqref{q} on $r+w\le N-2$, every path of length $N$ with $k$ up-moves has $\mathbb{Q}$-probability $p_k/\binom{N}{k}$ and $\mathbb{Q}^\alpha$-probability $s_kp_k/(S_0\,\binom{N}{k})$. By \eqref{eq:truncated}, these are $\int x^k(1-x)^{N-k}d\mu_q$ and $\int x^k(1-x)^{N-k}d\mu_\alpha$, respectively. Summing over the continuations of a path of length $t<N$, we see that the path probabilities of length $t$ under $\mathbb{Q}$ and $\mathbb{Q}^\alpha$ are given by \eqref{eq:pathprob} with $\mu_q$ and $\mu_\alpha$. Hence the one-step probabilities $q_{r,w}$ and $\alpha_{r,w}=u_{r,w}q_{r,w}$ of the given tree coincide with the moment ratios \eqref{q sol} and \eqref{alpha sol} for $r+w\le N-1$. We define $u_{r,w}:=\alpha_{r,w}/q_{r,w}$ and $d_{r,w}:=(1-\alpha_{r,w})/(1-q_{r,w})$ for $r+w\ge N$ by means of the moment ratios, so that these identities hold on $\mathbb{Z}_+^2$. By Theorem \ref{main1}, the moment ratios satisfy \eqref{q} and \eqref{alpha} on $\mathbb{Z}_+^2$. Dividing \eqref{alpha} by \eqref{q}, we obtain \eqref{recombination}, and a direct computation shows that \eqref{risk} holds since $\alpha_{r,w}\neq q_{r,w}$. Finally, \eqref{upanddown} follows from $\alpha_{r,w}>q_{r,w}$ (Remark \ref{rem:ordering}).
\end{proof}

\begin{rem}
The sets of sequences of the form \eqref{eq:truncated} are the images of the probability measures on $[0,1]$ under a linear map, and hence they are convex. Since the second condition in \eqref{eq:truncated} is linear in $(p_k)$ for fixed terminal prices $(s_k)$, the extendability can be imposed as a convex constraint in the optimization by which Rubinstein \cite{Rubinstein1994} and Jackwerth \cite{Jackwerth1997} determine implied trees. Membership in these sets is a truncated Hausdorff moment problem (see Akhiezer \cite{Akhiezer}). The condition $\alpha_{r,w}>q_{r,w}$ for $r+w\ge N$ holds, for instance, if $\mu_\alpha\neq\mu_q$ and $\mu_\alpha$ dominates $\mu_q$ in the likelihood-ratio order (Remark \ref{rem:ordering}).
\end{rem}

Finally, we note that each tree of Theorem \ref{main1} is an exact model rather than an approximation: since $\mu_q((0,1))>0$, the moment ratio $q_{r,w}$ lies in $(0,1)$ at every node, no truncation of probabilities is needed, and the stock price is an exact $\mathbb{Q}$-martingale. This should be compared with the recombining approximations of one-dimensional diffusions by Nelson and Ramaswamy \cite{NelsonRamaswamy1990}, in which the transition probabilities have to be truncated near the boundary of $[0,1]$ and the discrete stock price is a martingale only asymptotically; moreover, the path probabilities of such trees depend on the whole path and not only on the terminal node, so that Proposition \ref{prop:factor} does not apply to them.

\section{Scaling Limit}\label{sec:3}

In this section we let the number of trading dates tend to infinity.
By Remark \ref{rem:LR}, the latent variable $x$ of the urn governs the \emph{up-probability} of the tree, both under $\mathbb{Q}$ and under $\mathbb{Q}^\alpha$.
After scaling, it becomes a random \emph{drift} of the driving random walk, while the volatility of the stock is produced by the discrepancy between the two mixing measures $\mu_\alpha$ and $\mu_q$.
We first establish the convergence of European option prices to a generalized Black-Scholes formula (Section \ref{sec:3.2}), identify the limiting continuous-time diffusion and its financial interpretation (Section \ref{sec:3.3}), examine concrete examples (Section \ref{sec:3.4}), characterize the class of limiting local volatility models via Widder's theorem (Section \ref{sec:3.5}), and finally establish functional convergence in the Skorokhod space for path-dependent claims (Section \ref{sec:3.func}).

Throughout this section we assume $R_0=W_0=0$.
This is no loss of generality: for general $(R_0,W_0)$ it suffices to replace $\mu_q$ and $\mu_\alpha$ by $\hat{\mu}_q$ and $\hat{\mu}_\alpha$.

\subsection{Scaling and the drift variable}\label{sec:3.1}

From now on we fix a maturity $T>0$ independent of $n$, and the number of trading dates in $[0,T]$ is $n$.
We write $\Delta_n:=T/n$, $h_n:=\sqrt{\Delta_n}$, $t_j:=j\Delta_n$, and we let the mixing measures depend on $n$: $\mu^{(n)}_q$, $\mu^{(n)}_\alpha$, with the corresponding $q^{(n)}_{r,w}$, $\alpha^{(n)}_{r,w}$, $u^{(n)}_{r,w}$, $d^{(n)}_{r,w}$, $\mathbb{Q}_n$, and stock price
$S^{(n)}_{t_j}=s^{(n)}(R_j,W_j)$.
We introduce the scaled random walk
\begin{equation*}
X^{(n)}_{t_j}:=h_n(R_j-W_j)=h_n(2R_j-j),\qquad j=0,1,\dots,n,
\end{equation*}
and the \emph{drift variable}
\begin{equation}\label{eq:drift_variable}
\vartheta_n(x):=\frac{2x-1}{h_n},\qquad x\in[0,1],\qquad\text{equivalently}\qquad x=\frac{1+\vartheta h_n}{2}.
\end{equation}
Let $\nu^{(n)}_q:=\mu^{(n)}_q\circ\vartheta_n^{-1}$ and $\nu^{(n)}_\alpha:=\mu^{(n)}_\alpha\circ\vartheta_n^{-1}$, which are probability measures on $[-1/h_n,1/h_n]$.
For $0\le k\le j\le n$ and $|\vartheta|\le 1/h_n$ we put
\begin{equation*}
L_n(j,k;\vartheta):=(1+\vartheta h_n)^k(1-\vartheta h_n)^{j-k}=2^jx^k(1-x)^{j-k},\quad x=\tfrac{1+\vartheta h_n}{2}.
\end{equation*}
By \eqref{stockprice-2}, the factor $2^j$ cancels and
\begin{equation}\label{eq:LR_scaled}
S^{(n)}_{t_j}=S_0\,\frac{\int L_n(j,R_j;\vartheta)\,\nu^{(n)}_\alpha(d\vartheta)}{\int L_n(j,R_j;\vartheta)\,\nu^{(n)}_q(d\vartheta)}.
\end{equation}
By the de Finetti representation \eqref{eq:pathprob}, under $\mathbb{Q}_n$ the walk $X^{(n)}$ is, conditionally on $\vartheta$ distributed as $\nu^{(n)}_q$, a random walk whose increments take the values $\pm h_n$ with probabilities $(1\pm\vartheta h_n)/2$; each increment has mean $\vartheta\Delta_n$ and variance $\Delta_n(1-\vartheta^2\Delta_n)$.
Thus $\vartheta$ is a random drift, and the variance per unit time of the walk tends to $1$ whatever the value of $\vartheta$.
The same holds under $\mathbb{Q}^\alpha_n$ with $\nu^{(n)}_\alpha$ in place of $\nu^{(n)}_q$.

\begin{ass}\label{ass:weak}
There exist probability measures $\nu_q$ and $\nu_\alpha$ on $\mathbb{R}$ such that $\nu^{(n)}_q\to\nu_q$ and $\nu^{(n)}_\alpha\to\nu_\alpha$ weakly as $n\to\infty$.
\end{ass}

For $t>0$ and $x\in\mathbb{R}$ we define
\begin{equation}\label{eq:H}
H_\bullet(t,x):=\int_{\mathbb{R}}e^{\vartheta x-\frac{\vartheta^2t}{2}}\,\nu_\bullet(d\vartheta),\quad \bullet\in\{q,\alpha\},
\qquad
\Lambda(t,x):=\frac{H_\alpha(t,x)}{H_q(t,x)}.
\end{equation}
Since $e^{\vartheta x-\vartheta^2t/2}=e^{x^2/(2t)}e^{-\frac t2(\vartheta-x/t)^2}\le e^{x^2/(2t)}$, the integrals are finite, and $H_\bullet$ is continuous and strictly positive on $(0,\infty)\times\mathbb{R}$ by dominated convergence.
Let $\varphi_t$ be the density of $N(0,t)$. Since $\varphi_t(x)e^{\vartheta x-\vartheta^2t/2}=\varphi_t(x-\vartheta t)$,
\begin{equation}\label{eq:mixture_density}
p_\bullet(t,x):=\varphi_t(x)H_\bullet(t,x)=\int_{\mathbb{R}}\varphi_t(x-\vartheta t)\,\nu_\bullet(d\vartheta)
\end{equation}
is the density of $B_t+\vartheta t$, where $B$ is a standard Brownian motion and $\vartheta\sim\nu_\bullet$ is independent of $B$.
Thus $\Lambda(t,\cdot)=p_\alpha(t,\cdot)/p_q(t,\cdot)$ is again a likelihood ratio: \eqref{eq:H} is the continuous counterpart of \eqref{eq:LR}.

\subsection{Convergence of the option prices}\label{sec:3.2}

For $0<t_0\le T$ and $M>0$ let
$\mathcal{K}_n(t_0,M):=\{(j,k):\,t_0\le t_j\le T,\ 0\le k\le j,\ |x_{j,k}|\le M\}$, where $x_{j,k}:=h_n(2k-j)$.

\begin{lem}\label{lem:Ln}
Let $0<t_0\le T$ and $M>0$. There exist $C=C(t_0,M)$ and $n_0$ such that for $n\ge n_0$, $(j,k)\in\mathcal{K}_n(t_0,M)$ and $|\vartheta|\le1/h_n$,
\begin{equation}\label{eq:Ln_bound}
L_n(j,k;\vartheta)\le C\exp\Big(-\frac{t_0}{2}\Big(\vartheta-\frac{x_{j,k}}{t_j}\Big)^2\Big).
\end{equation}
Moreover, for every $A>0$,
\begin{equation}\label{eq:Ln_local}
\lim_{n\to\infty}\sup_{(j,k)\in\mathcal{K}_n(t_0,M)}\ \sup_{|\vartheta|\le A}\Big|L_n(j,k;\vartheta)-e^{\vartheta x_{j,k}-\frac{\vartheta^2t_j}{2}}\Big|=0.
\end{equation}
\end{lem}

\begin{proof}
Write $p=k/j$ and $\xi=(1+\vartheta h_n)/2$, and let $\mathrm{H}(p)=-p\ln p-(1-p)\ln(1-p)$ and $D(p\|\xi)=p\ln\frac p\xi+(1-p)\ln\frac{1-p}{1-\xi}$. Then
\begin{equation*}
\ln L_n(j,k;\vartheta)=j\big(\ln2-\mathrm{H}(p)\big)-jD(p\|\xi).
\end{equation*}
Since $j=t_j/h_n^2$ and $p-\frac12=\frac{h_n x_{j,k}}{2t_j}$ with $|p-\frac12|\le\frac{Mh_n}{2t_0}$, the expansion $\ln2-\mathrm{H}(\frac12+\varepsilon)=2\varepsilon^2+O(\varepsilon^4)$ gives $j(\ln2-\mathrm{H}(p))=\frac{x_{j,k}^2}{2t_j}+O(h_n^2)\le\frac{M^2}{2t_0}+1$ for large $n$.
By Pinsker's inequality $D(p\|\xi)\ge2(p-\xi)^2=\frac{h_n^2}{2}\big(\frac{x_{j,k}}{t_j}-\vartheta\big)^2$, hence $jD(p\|\xi)\ge\frac{t_0}{2}\big(\vartheta-\frac{x_{j,k}}{t_j}\big)^2$. This proves \eqref{eq:Ln_bound} with $C=e^{M^2/(2t_0)+1}$.
For $|\vartheta|\le A$ we have $\ln(1\pm\vartheta h_n)=\pm\vartheta h_n-\frac{\vartheta^2h_n^2}{2}+O(h_n^3)$ uniformly, so
$\ln L_n(j,k;\vartheta)=\vartheta x_{j,k}-\frac{\vartheta^2t_j}{2}+O(Th_n)$ uniformly on $\mathcal{K}_n(t_0,M)\times[-A,A]$.
Since both exponents are bounded there, \eqref{eq:Ln_local} follows.
\end{proof}

\begin{prop}\label{prop:lattice}
Under Assumption \ref{ass:weak}, for every $0<t_0\le T$ and $M>0$,
\begin{equation*}
\lim_{n\to\infty}\sup_{(j,k)\in\mathcal{K}_n(t_0,M)}\Big|s^{(n)}(k,j-k)-S_0\Lambda(t_j,x_{j,k})\Big|=0.
\end{equation*}
\end{prop}

\begin{proof}
Let $\bullet\in\{q,\alpha\}$ and write $f_{t,x}(\vartheta):=e^{\vartheta x-\vartheta^2t/2}$.
By Skorokhod's representation theorem (see Billingsley \cite{Billingsley}) there are random variables $\Theta_n\sim\nu^{(n)}_\bullet$ and $\Theta\sim\nu_\bullet$ on a common probability space with $\Theta_n\to\Theta$ almost surely.
For $(j,k)\in\mathcal{K}_n(t_0,M)$ and $A\ge 2M/t_0$,
\begin{equation*}
\begin{split}
&\Big|\int L_n(j,k;\vartheta)\nu^{(n)}_\bullet(d\vartheta)-H_\bullet(t_j,x_{j,k})\Big|\\
&\le\mathbb{E}\big[|L_n(j,k;\Theta_n)-f_{t_j,x_{j,k}}(\Theta_n)|1_{\{|\Theta_n|\le A\}}\big]\\
&\quad+\mathbb{E}\big[(L_n(j,k;\Theta_n)+f_{t_j,x_{j,k}}(\Theta_n))1_{\{|\Theta_n|>A\}}\big]\\
&\quad+\mathbb{E}\Big[\sup_{t\in[t_0,T],|x|\le M}|f_{t,x}(\Theta_n)-f_{t,x}(\Theta)|\Big].
\end{split}
\end{equation*}
The first term tends to $0$ uniformly by \eqref{eq:Ln_local}.
Since $|x_{j,k}/t_j|\le M/t_0\le A/2$, \eqref{eq:Ln_bound} and the identity $f_{t,x}(\vartheta)=e^{x^2/(2t)}e^{-\frac t2(\vartheta-x/t)^2}$ show that the second term is bounded by $2C e^{-t_0A^2/8}$, which is arbitrarily small for large $A$.
The third term tends to $0$ by bounded convergence, because $(t,x,\vartheta)\mapsto f_{t,x}(\vartheta)$ is uniformly continuous on compact sets and bounded by $e^{M^2/(2t_0)}$ on $[t_0,T]\times[-M,M]\times\mathbb{R}$.
Hence $\int L_n\,d\nu^{(n)}_\bullet\to H_\bullet$ uniformly on $\mathcal{K}_n(t_0,M)$.
Since $H_q$ is continuous and strictly positive, it is bounded away from $0$ on $[t_0,T]\times[-M,M]$, and the claim follows from \eqref{eq:LR_scaled}.
\end{proof}

\begin{prop}\label{prop:terminal}
Under Assumption \ref{ass:weak}, the law of $X^{(n)}_T$ under $\mathbb{Q}_n$ converges weakly to the law of
\begin{equation*}
X_T:=\sqrt{T}Z+\vartheta T,
\end{equation*}
where $Z\sim N(0,1)$ and $\vartheta\sim\nu_q$ are independent; its density is $p_q(T,\cdot)$ in \eqref{eq:mixture_density}.
\end{prop}

\begin{proof}
Conditionally on $\vartheta$, the characteristic function of $X^{(n)}_T$ is
\begin{equation*}
\phi_n(u;\vartheta)=\big(\cos(uh_n)+i\vartheta h_n\sin(uh_n)\big)^n,
\end{equation*}
and $|\phi_n|\le1$ since $|\vartheta h_n|\le1$.
Uniformly in $|\vartheta|\le A$,
\begin{equation*}
\ln\phi_n(u;\vartheta)=n\ln\Big(1-\frac{u^2h_n^2}{2}+iu\vartheta h_n^2+O(h_n^3)\Big)\to iu\vartheta T-\frac{u^2T}{2}.
\end{equation*}
Using the Skorokhod coupling $\Theta_n\to\Theta$ as in the proof of Proposition \ref{prop:lattice}, we obtain
\begin{equation*}
\mathbb{E}^{\mathbb{Q}_n}\big[e^{iuX^{(n)}_T}\big]=\mathbb{E}[\phi_n(u;\Theta_n)]\to\mathbb{E}\big[e^{iu\Theta T-u^2T/2}\big],
\end{equation*}
and L\'evy's continuity theorem completes the proof.
\end{proof}

\begin{thm}\label{thm:limit_price}
Suppose Assumption \ref{ass:weak} holds, and let $G:[0,\infty)\to\mathbb{R}$ be continuous with $|G(s)|\le C_G(1+s)$. Then
\begin{equation}\label{eq:limit_price}
\begin{split}
\lim_{n\to\infty}\pi_n(G)&=\mathbb{E}\big[G\big(S_0\Lambda(T,X_T)\big)\big]\\
&=\int_{\mathbb{R}}\int_{\mathbb{R}}G\big(S_0\Lambda(T,\vartheta T+\sqrt{T}z)\big)\varphi_1(z)\,dz\,\nu_q(d\vartheta),
\end{split}
\end{equation}
where $\pi_n(G)=\mathbb{E}^{\mathbb{Q}_n}[G(S^{(n)}_T)]$ and $X_T$ is as in Proposition \ref{prop:terminal}.
\end{thm}

\begin{proof}
We have $S^{(n)}_T=g_n(X^{(n)}_T)$, where $g_n(x_{n,k}):=s^{(n)}(k,n-k)$ is defined on the lattice $\{x_{n,k}\}_{k=0}^n$.
By Proposition \ref{prop:lattice} with $t_0=T$, $g_n(x_n)\to S_0\Lambda(T,x)$ whenever lattice points $x_n$ converge to $x$.
By Proposition \ref{prop:terminal} and the extended continuous mapping theorem (see Billingsley \cite{Billingsley}), $S^{(n)}_T\to S_T:=S_0\Lambda(T,X_T)$ in law.
Moreover, $\mathbb{E}^{\mathbb{Q}_n}[S^{(n)}_T]=S_0$ by the martingale property, and
\begin{equation*}
\mathbb{E}[S_T]=S_0\int_{\mathbb{R}}\Lambda(T,x)p_q(T,x)\,dx=S_0\int_{\mathbb{R}}p_\alpha(T,x)\,dx=S_0.
\end{equation*}
Non-negative random variables converging in law with converging expectations are uniformly integrable (see Billingsley \cite{Billingsley}); hence so is $\{G(S^{(n)}_T)\}_n$ by the linear growth of $G$, and $\pi_n(G)\to\mathbb{E}[G(S_T)]$.
\end{proof}

\begin{cor}\label{cor:call}
In addition to the assumptions of Theorem \ref{thm:limit_price}, suppose that $x\mapsto\Lambda(T,x)$ is non-decreasing (see Proposition \ref{prop:SDE} (iii) for a sufficient condition). For $K>0$ put $a_K:=\inf\{x\in\mathbb{R}:S_0\Lambda(T,x)>K\}\in[-\infty,\infty]$. Then
\begin{equation}\label{eq:call_limit}
\begin{split}
\lim_{n\to\infty}\mathbb{E}^{\mathbb{Q}_n}[(S^{(n)}_T-K)_+]
&=S_0\int_{\mathbb{R}}\Phi\Big(\frac{\vartheta T-a_K}{\sqrt{T}}\Big)\nu_\alpha(d\vartheta)\\
&\quad-K\int_{\mathbb{R}}\Phi\Big(\frac{\vartheta T-a_K}{\sqrt{T}}\Big)\nu_q(d\vartheta),
\end{split}
\end{equation}
where $\Phi$ is the standard normal distribution function.
\end{cor}

\begin{proof}
By monotonicity, $\{S_0\Lambda(T,X_T)>K\}=\{X_T>a_K\}$ up to a null set. By Theorem \ref{thm:limit_price},
the limit equals $S_0\int_{a_K}^\infty\Lambda(T,x)p_q(T,x)dx-K\int_{a_K}^\infty p_q(T,x)dx
=S_0\int_{a_K}^\infty p_\alpha(T,x)dx-K\int_{a_K}^\infty p_q(T,x)dx$, and \eqref{eq:mixture_density} gives \eqref{eq:call_limit}.
\end{proof}

Formula \eqref{eq:call_limit} is the continuous counterpart of Theorem \ref{2.9}: the first term is $S_0\mathbb{Q}^\alpha(S_T>K)$, where under $\mathbb{Q}^\alpha$ the drift has law $\nu_\alpha$.
The Black-Scholes formula is recovered when $\nu_q=\delta_{\vartheta_0}$ and $\nu_\alpha=\delta_{\vartheta_0+\sigma}$ with $\sigma>0$; indeed, then $\ln\Lambda(T,x)=\sigma x-\sigma\vartheta_0T-\frac{\sigma^2T}{2}$ and $X_T-\vartheta_0T\sim N(0,T)$.

\begin{rem}
Every pair $(\nu_q,\nu_\alpha)$ of probability measures on $\mathbb{R}$ arises as a limit in Assumption \ref{ass:weak}.
For instance, let $\nu^{(n)}_\bullet$ be $\nu_\bullet$ conditioned on $(-1/h_n,1/h_n)$ and let $\mu^{(n)}_\bullet$ be its image under $\vartheta\mapsto(1+\vartheta h_n)/2$.
Condition \eqref{upanddown} is then a separate requirement on the pair (Remark \ref{rem:ordering}).
\end{rem}

\subsection{The limiting continuous-time model}\label{sec:3.3}

Theorem \ref{thm:limit_price} identifies the limit of the terminal prices. The following proposition describes the continuous-time model behind it.

\begin{prop}\label{prop:SDE}
Assume that $\int e^{c|\vartheta|}\nu_\bullet(d\vartheta)<\infty$ for all $c>0$ and $\bullet\in\{q,\alpha\}$.
Let $B$ be a standard Brownian motion and $\vartheta\sim\nu_q$ independent of $B$, put $X_t:=B_t+\vartheta t$, and let $(\mathcal{F}^X_t)$ be the filtration generated by $X$. Let
\begin{equation*}
m_\bullet(t,x):=\partial_x\ln H_\bullet(t,x)=\frac{\int\vartheta e^{\vartheta x-\vartheta^2t/2}\nu_\bullet(d\vartheta)}{\int e^{\vartheta x-\vartheta^2t/2}\nu_\bullet(d\vartheta)},
\end{equation*}
which is the posterior mean of the drift under the prior $\nu_\bullet$ given $X_t=x$. Then:
\begin{enumerate}[(i)]
\item $\widetilde{W}_t:=X_t-\int_0^tm_q(s,X_s)\,ds$ is an $(\mathcal{F}^X_t)$-Brownian motion;
\item $S_t:=S_0\Lambda(t,X_t)$ is an $(\mathcal{F}^X_t)$-martingale satisfying
\begin{equation}\label{eq:SDE}
\begin{split}
&dS_t=\sigma(t,X_t)S_t\,d\widetilde{W}_t,\\
&\sigma(t,x):=m_\alpha(t,x)-m_q(t,x)=\partial_x\ln\Lambda(t,x);
\end{split}
\end{equation}
\item if $\nu_\alpha$ dominates $\nu_q$ in the likelihood-ratio order, then $\sigma\ge0$, so that $x\mapsto\Lambda(t,x)$ is non-decreasing; if moreover $\nu_\alpha\neq\nu_q$, then $\sigma>0$ and $x\mapsto\Lambda(t,x)$ is strictly increasing.
\end{enumerate}
\end{prop}

\begin{proof}
(i) Given $\mathcal{F}^X_t$, the conditional law of $\vartheta$ has density proportional to $e^{\vartheta X_t-\vartheta^2t/2}$ with respect to $\nu_q$, so $\mathbb{E}[\vartheta|\mathcal{F}^X_t]=m_q(t,X_t)$, and (i) is the innovation theorem of filtering theory (see Liptser and Shiryaev \cite{LiptserShiryaev}).
(ii) The exponential moment assumption allows differentiation under the integral sign, so $H_\bullet$ is smooth on $[0,\infty)\times\mathbb{R}$ and solves $\partial_tH_\bullet+\frac12\partial_{xx}H_\bullet=0$. By It\^o's formula,
$d\ln H_\bullet(t,X_t)=m_\bullet(t,X_t)\,dX_t-\frac12m_\bullet(t,X_t)^2\,dt$. Therefore
\begin{equation*}
d\ln S_t=(m_\alpha-m_q)\,dX_t-\tfrac12(m_\alpha^2-m_q^2)\,dt=\sigma\,d\widetilde{W}_t-\tfrac12\sigma^2\,dt,
\end{equation*}
which is \eqref{eq:SDE}. $S$ is a positive local martingale with $\mathbb{E}[S_t]=S_0$ (as in the proof of Theorem \ref{thm:limit_price}), hence a martingale.
(iii) The likelihood-ratio order is preserved under multiplication of both measures by $e^{\vartheta x-\vartheta^2t/2}$ and normalization, so the posterior under $\nu_\alpha$ dominates the one under $\nu_q$ stochastically, and $m_\alpha\ge m_q$. If $\nu_\alpha\neq\nu_q$, the two posteriors are distinct, and a stochastic dominance between two distinct integrable laws implies a strict inequality between their means.
\end{proof}

\begin{rem}\label{rem:complete}
The model is driven by the single Brownian motion $\widetilde{W}$; since $m_q$ is locally Lipschitz under the assumption of Proposition \ref{prop:SDE}, $X$ is the pathwise unique strong solution of $dX_t=m_q(t,X_t)dt+d\widetilde{W}_t$, so that $\mathcal{F}^X=\mathcal{F}^{\widetilde{W}}$ and the market is complete, in accordance with the completeness of the binomial trees.
The limiting model has a transparent Bayesian interpretation: the market does not know the drift $\vartheta$ of $X$, and the volatility of the stock at time $t$ is the difference between the posterior means of $\vartheta$ computed under the two priors $\nu_\alpha$ and $\nu_q$.
Under $\mathbb{Q}^\alpha$, defined by $d\mathbb{Q}^\alpha/d\mathbb{Q}|_{\mathcal{F}^X_t}=S_t/S_0$ as in Lemma \ref{lem:Qalpha}, the process $X$ is again a Brownian motion with a random drift, now distributed as $\nu_\alpha$; this is the continuous counterpart of Remark \ref{rem:LR}.
\end{rem}

\subsubsection{Physical measure and the market price of risk}

So far the model has been specified under the pricing measure only. A physical measure is naturally introduced as a third prior on the same drift parameter.

\begin{prop}\label{prop:MPR}
Let $\nu_P$ be a probability measure on $\mathbb{R}$ such that
$\int e^{c|\vartheta|}\nu_P(d\vartheta)<\infty$ for all $c>0$, and let $\mathbb{P}$ be a probability measure under which $X_t=B^P_t+\vartheta t$, where $B^P$ is a standard Brownian motion and $\vartheta\sim\nu_P$ is independent of $B^P$. Define $H_P$ and $m_P$ as in \eqref{eq:H} and Proposition \ref{prop:SDE} with $\nu_P$ in place of~$\nu_\bullet$. Then, for every $t>0$, $\mathbb{P}$ and $\mathbb{Q}$ are equivalent on $\mathcal{F}^X_t$ with
\begin{equation*}
\frac{d\mathbb{Q}}{d\mathbb{P}}\Big|_{\mathcal{F}^X_t}=\frac{H_q(t,X_t)}{H_P(t,X_t)},
\end{equation*}
the process $W^P_t:=X_t-\int_0^tm_P(s,X_s)\,ds$ is a $(\mathbb{P},\mathcal{F}^X_t)$-Brownian motion, and
\begin{equation}\label{eq:MPR}
\begin{split}
&dS_t=\sigma(t,X_t)S_t\big(\lambda(t,X_t)\,dt+dW^P_t\big),\\
&\lambda(t,x):=m_P(t,x)-m_q(t,x).
\end{split}
\end{equation}
\end{prop}

\begin{proof}
Conditionally on $\vartheta$, the law of $(X_s)_{s\le t}$ has density $e^{\vartheta X_t-\vartheta^2t/2}$ with respect to the Wiener measure by Girsanov's theorem. Integrating in $\vartheta$, the law of $(X_s)_{s\le t}$ under the prior $\nu$ has the strictly positive density $H_\nu(t,X_t)$ with respect to the Wiener measure, for $\nu=\nu_q,\nu_P$. This gives the equivalence and the density. The second assertion is Proposition \ref{prop:SDE} (i) applied to $\nu_P$, and \eqref{eq:MPR} follows from \eqref{eq:SDE} and $\widetilde{W}_t=W^P_t+\int_0^t(m_P-m_q)(s,X_s)\,ds$.
\end{proof}

Thus the three measures $\mathbb{P}$, $\mathbb{Q}$ and $\mathbb{Q}^\alpha$ correspond to three priors $\nu_P$, $\nu_q$ and $\nu_\alpha$ on one and the same unobservable drift, every change of measure is a change of prior, and
\begin{equation*}
\text{market price of risk}=m_P-m_q,\qquad \text{volatility}=m_\alpha-m_q.
\end{equation*}
The same structure is present in the discrete model: if, under $\mathbb{P}$ of Section \ref{sec2}, the increments $(\Delta R_t)$ are exchangeable with de Finetti measure $\mu_P$, then $d\mathbb{Q}/d\mathbb{P}|_{\mathcal{F}_t}$ is the ratio of the de Finetti mixtures with mixing measures $\mu_q$ and $\mu_P$.
When $\nu_q=\delta_0$, the process $X$ is a $\mathbb{Q}$-Brownian motion, its $\mathbb{P}$-drift $\vartheta$ is an unknown market price of risk, and $m_P$ is its filtered estimate; this is the setting of Bayesian adaptive portfolio optimization (see Karatzas and Zhao \cite{KaratzasZhao}).

\subsubsection{A financial interpretation of $\nu_q$ and $\nu_\alpha$}

\begin{prop}\label{prop:fundamental}
Under the assumption of Proposition \ref{prop:SDE}, suppose that $\nu_\alpha$ is absolutely continuous with respect to $\nu_q$, and let $g:=d\nu_\alpha/d\nu_q$. Then
\begin{equation}\label{eq:fundamental}
S_t=S_0\,\mathbb{E}^{\mathbb{Q}}\big[g(\vartheta)\,\big|\,\mathcal{F}^X_t\big],\qquad t\ge0,
\end{equation}
and $S_t\to S_0g(\vartheta)$ almost surely and in $L^1(\mathbb{Q})$ as $t\to\infty$. Moreover,
\begin{equation}\label{eq:vol_cov}
\sigma(t,X_t)=\frac{\mathrm{Cov}^{\mathbb{Q}}\big(\vartheta,g(\vartheta)\,\big|\,\mathcal{F}^X_t\big)}{\mathbb{E}^{\mathbb{Q}}\big[g(\vartheta)\,\big|\,\mathcal{F}^X_t\big]},
\end{equation}
and $\nu_\alpha$ dominates $\nu_q$ in the likelihood-ratio order if and only if $g$ can be chosen non-decreasing.
\end{prop}

\begin{proof}
Since the posterior of $\vartheta$ given $\mathcal{F}^X_t$ has density proportional to $e^{\vartheta X_t-\vartheta^2t/2}$ with respect to $\nu_q$,
$\mathbb{E}^{\mathbb{Q}}[g(\vartheta)|\mathcal{F}^X_t]=H_\alpha(t,X_t)/H_q(t,X_t)=\Lambda(t,X_t)$, which is \eqref{eq:fundamental}. Since $X_t/t\to\vartheta$ almost surely, $\vartheta$ is $\mathcal{F}^X_\infty$-measurable, and the martingale convergence theorem gives the convergence. Similarly,
$m_\alpha(t,X_t)=\mathbb{E}^{\mathbb{Q}}[\vartheta g(\vartheta)|\mathcal{F}^X_t]/\mathbb{E}^{\mathbb{Q}}[g(\vartheta)|\mathcal{F}^X_t]$ and $m_q(t,X_t)=\mathbb{E}^{\mathbb{Q}}[\vartheta|\mathcal{F}^X_t]$, whose difference is \eqref{eq:vol_cov}. The last assertion is the definition of the likelihood-ratio order.
\end{proof}

Proposition \ref{prop:fundamental} suggests the following reading of the model.
The drift $\vartheta$ is an unobservable \emph{fundamental} of the firm, $X$ is the \emph{information process} (the flow of news) about it, and $S_0g(\vartheta)$ is the fundamental value of the stock, which is revealed only asymptotically.
The stock price is the risk-neutral expectation of the fundamental value given the news, as in the information-based approach to asset pricing of Brody, Hughston and Macrina \cite{BHM2008}, where the information about a cash flow is revealed at a finite horizon by a Brownian bridge.
In this reading:
\begin{itemize}
\item $\nu_q$ is the system of \emph{state prices of the fundamental}: $\nu_q(A)=\mathbb{Q}(\vartheta\in A)$ is the price of the claim paying one unit when the fundamental turns out to lie in $A$;
\item $\nu_\alpha$ is the distribution of the fundamental \emph{weighted by the value of the stock}: $S_0\nu_\alpha(A)=S_0\mathbb{E}^{\mathbb{Q}}[g(\vartheta)1_A(\vartheta)]$ is the price of the claim delivering the fundamental value of the stock when the fundamental lies in $A$, i.e., $\nu_\alpha$ is the law of $\vartheta$ under the stock-numeraire measure $\mathbb{Q}^\alpha$;
\item $\nu_P$ of Proposition \ref{prop:MPR} is the objective belief about the fundamental; if the pricing kernel is a function $M(\vartheta)$ of the fundamental, then $\nu_q(d\vartheta)\propto M(\vartheta)\nu_P(d\vartheta)$.
\end{itemize}
The ordering condition \eqref{upanddown}, in its limiting form (iii) of Proposition \ref{prop:SDE}, says that a larger fundamental (better news) means a larger value of the firm, and \eqref{eq:vol_cov} shows that the volatility is generated by learning: it is the residual uncertainty about the fundamental, measured through its covariance with the value, and it decays as the uncertainty is resolved.
Note that a common shift of all priors, $\vartheta\mapsto\vartheta+c$, changes $X$ into $X+ct$ and $\Lambda(t,x)$ into $\Lambda(t,x-ct)$, and leaves the model unchanged; only the relative position of the priors is observable.

\subsubsection{Relation to Takaoka's model}

\begin{rem}\label{rem:Takaoka}
If $\nu_q=\delta_0$, then $X=B$ is a Brownian motion under the pricing measure and
\begin{equation*}
S_t=S_0\int_{\mathbb{R}}e^{\vartheta B_t-\frac{\vartheta^2t}{2}}\,\nu_\alpha(d\vartheta),
\end{equation*}
a mixture of geometric Brownian motions driven by one and the same Brownian motion, with volatility parameter distributed as $\nu_\alpha$.
This is the type of Markovian, complete-market generalization of the Black-Scholes model studied by Takaoka \cite{Takaoka2006, Takaoka2010}.
Hence the scaling limits of the P\'olya type trees contain Takaoka's class and extend it through the ratio form \eqref{eq:H}.
In this case $\nu_\alpha$ is not absolutely continuous with respect to $\nu_q$ unless $\nu_\alpha=\delta_0$, so that Proposition \ref{prop:fundamental} does not apply; indeed $S_t\to0$ almost surely if $\nu_\alpha(\{0\})=0$.
\end{rem}

\subsection{Examples}\label{sec:3.4}

\subsubsection{Beta priors: the P\'olya urn}

Let $\kappa>0$, $\delta>0$, $n>\delta^2/\kappa^2$, and let $\mu^{(n)}_q=Be(n\kappa,n\kappa)$ and $\mu^{(n)}_\alpha=Be(n\kappa+\delta\sqrt n,\,n\kappa-\delta\sqrt n)$. By \eqref{q sol} and \eqref{alpha sol},
\begin{equation*}
q_{r,w}^{(n)}=\frac{r+n\kappa}{r+w+2n\kappa},\qquad \alpha_{r,w}^{(n)}=\frac{r+n\kappa+\delta\sqrt n}{r+w+2n\kappa},
\end{equation*}
so that $(R,W)$ is a P\'olya urn under $\mathbb{Q}_n$ (with initial composition $(n\kappa,n\kappa)$) and
\begin{equation}\label{eq:beta_ud}
u_{r,w}^{(n)}=1+\frac{\delta\sqrt n}{r+n\kappa},\qquad d_{r,w}^{(n)}=1-\frac{\delta\sqrt n}{w+n\kappa},
\end{equation}
which satisfy \eqref{upanddown}.

\begin{prop}\label{prop:beta}
Let $v:=\frac{1}{2\kappa T}$ and $m:=\frac{\delta}{\kappa\sqrt T}$. Then $\nu^{(n)}_q\to N(0,v)$ and $\nu^{(n)}_\alpha\to N(m,v)$ weakly,
\begin{equation}\label{eq:beta_Lambda}
\Lambda(t,x)=\exp\Big(\frac{m\,x}{1+vt}-\frac{m^2t}{2(1+vt)}\Big),
\qquad \sigma(t,x)=\sigma(t)=\frac{m}{1+vt},
\end{equation}
and, for every $G$ as in Theorem \ref{thm:limit_price},
\begin{equation}\label{eq:beta_limit}
\begin{split}
&\lim_{n\to\infty}\pi_n(G)=\mathbb{E}\Big[G\Big(S_0e^{\Sigma Z-\frac{\Sigma^2}{2}}\Big)\Big],\\
&\Sigma^2=\int_0^T\sigma(t)^2dt=\frac{m^2T}{1+vT}=\frac{2\delta^2}{\kappa(2\kappa+1)}.
\end{split}
\end{equation}
\end{prop}

\begin{proof}
If $\xi\sim Be(a,b)$ with $a,b\to\infty$, then $(\xi-\mathbb{E}\xi)/\sqrt{\mathrm{Var}\,\xi}$ converges in law to $N(0,1)$ (write $\xi=\gamma_a/(\gamma_a+\gamma_b)$ with independent Gamma variables and apply the central limit theorem).
For $\mu^{(n)}_q$ we have $\mathbb{E}\xi=\frac12$ and $\mathrm{Var}\,\xi=\frac{1}{4(2n\kappa+1)}$, so $\vartheta_n(\xi)=\sqrt{n/T}(2\xi-1)$ has mean $0$ and variance $\frac{n}{T(2n\kappa+1)}\to v$.
For $\mu^{(n)}_\alpha$ we have $\mathbb{E}\xi=\frac12+\frac{\delta}{2\kappa\sqrt n}$ and $\mathrm{Var}\,\xi=\frac{n^2\kappa^2-n\delta^2}{4n^2\kappa^2(2n\kappa+1)}$, so $\vartheta_n(\xi)$ has mean $m$ and variance tending to $v$.
The formula for $\Lambda$ follows from the Gaussian integral $\int e^{\vartheta x-\vartheta^2t/2}\varphi_v(\vartheta-m)\,d\vartheta=(1+vt)^{-1/2}\exp\big(\frac{v x^2+2mx-m^2t}{2(1+vt)}\big)$, and $\sigma=\partial_x\ln\Lambda$.
Finally, under $\nu_q=N(0,v)$ we have $X_T\sim N(0,T(1+vT))$, so $\ln\Lambda(T,X_T)\sim N(-\Sigma^2/2,\Sigma^2)$, and \eqref{eq:beta_limit} follows from Theorem \ref{thm:limit_price}.
\end{proof}

Thus the P\'olya urn with Beta priors leads, in the limit, to a Black-Scholes model with the deterministic, decreasing volatility $\sigma(t)=m/(1+vt)$.
In terms of Proposition \ref{prop:fundamental}, $g(\vartheta)=\exp\big(\frac{m\vartheta}{v}-\frac{m^2}{2v}\big)$, i.e., a Gaussian fundamental with a lognormal value, and $\sigma(t)=\frac{m}{v}\mathrm{Var}^{\mathbb{Q}}(\vartheta|\mathcal{F}^X_t)$ is proportional to the posterior variance $v/(1+vt)$ of the Kalman filter.
The implied volatility $\Sigma/\sqrt T$ does not depend on the strike. For example, with $\delta=\kappa\sqrt T$ we get $m=1$ and $\Sigma^2/T=2\kappa/(2\kappa+1)$.
Smiles and skews arise as soon as $\nu_q$ or $\nu_\alpha$ is non-Gaussian, e.g., for mixtures of Beta priors or for the finite mixtures below.

\subsubsection{Finite mixtures}

Let $\vartheta_1<\dots<\vartheta_m$, and let $(w_i)$ and $(w'_i)$ be strictly positive weights summing to $1$, not identical, such that $w'_i/w_i$ is non-decreasing in $i$. For $n$ large enough that $|\vartheta_i|h_n<1$, put $\xi_{n,i}:=(1+\vartheta_ih_n)/2$ and
\begin{equation*}
\mu^{(n)}_q=\sum_{i=1}^mw_i\delta_{\xi_{n,i}},\qquad \mu^{(n)}_\alpha=\sum_{i=1}^mw'_i\delta_{\xi_{n,i}}.
\end{equation*}
By Remark \ref{rem:ordering}, \eqref{upanddown} holds, and
\begin{equation*}
s^{(n)}(k,j-k)=S_0\frac{\sum_iw'_i\xi_{n,i}^k(1-\xi_{n,i})^{j-k}}{\sum_iw_i\xi_{n,i}^k(1-\xi_{n,i})^{j-k}}.
\end{equation*}
Here $\nu^{(n)}_q=\nu_q=\sum_iw_i\delta_{\vartheta_i}$ and $\nu^{(n)}_\alpha=\nu_\alpha=\sum_iw'_i\delta_{\vartheta_i}$ do not depend on $n$, so Assumption \ref{ass:weak} and the assumption of Proposition \ref{prop:SDE} hold trivially, and Corollary \ref{cor:call} gives
\begin{equation*}
\begin{split}
\lim_{n\to\infty}\mathbb{E}^{\mathbb{Q}_n}[(S^{(n)}_T-K)_+]&=S_0\sum_{i=1}^mw'_i\,\Phi\Big(\frac{\vartheta_iT-a_K}{\sqrt T}\Big)\\
&\quad-K\sum_{i=1}^mw_i\,\Phi\Big(\frac{\vartheta_iT-a_K}{\sqrt T}\Big),
\end{split}
\end{equation*}
where $a_K$ is the unique solution (when it exists) of
\begin{equation*}
\sum_iw'_ie^{\vartheta_ia_K-\vartheta_i^2T/2}=\frac{K}{S_0}\sum_iw_ie^{\vartheta_ia_K-\vartheta_i^2T/2}.
\end{equation*}
In the reading of Proposition \ref{prop:fundamental}, the fundamental takes finitely many values $\vartheta_i$, with state prices $w_i$ and fundamental values $S_0w'_i/w_i$. The volatility $\sigma(t,x)$ is now state dependent, and the implied volatility exhibits a smile or skew.

\subsubsection{Takaoka type models}

Let $\mu^{(n)}_q=\delta_{1/2}$, so that $q^{(n)}_{r,w}\equiv\frac12$, and let $\mu^{(n)}_\alpha=\sum_iw'_i\delta_{(1+\vartheta'_ih_n)/2}$ with $\vartheta'_i>0$. Then $u^{(n)}_{r,w}=2\alpha^{(n)}_{r,w}>1>d^{(n)}_{r,w}=2(1-\alpha^{(n)}_{r,w})$, and by Remark \ref{rem:Takaoka} and Corollary \ref{cor:call},
\begin{equation*}
\lim_{n\to\infty}\mathbb{E}^{\mathbb{Q}_n}[(S^{(n)}_T-K)_+]=S_0\sum_iw'_i\,\Phi\Big(\vartheta'_i\sqrt T-\frac{a_K}{\sqrt T}\Big)-K\,\Phi\Big(-\frac{a_K}{\sqrt T}\Big),
\end{equation*}
where $a_K$ solves $\sum_iw'_ie^{\vartheta'_ia_K-\vartheta_i'^2T/2}=K/S_0$.

\subsection{The class of limiting models and the implied volatility}\label{sec:3.5}

We next discuss the position of the limiting models among the models of the volatility smile.

\begin{prop}\label{prop:localvol}
Under the assumption of Proposition \ref{prop:SDE}, suppose that $\nu_\alpha\neq\nu_q$ and $\nu_\alpha$ dominates $\nu_q$ in the likelihood-ratio order. Let $\psi(t,\cdot)$ be the inverse function of $x\mapsto S_0\Lambda(t,x)$. Then
\begin{equation*}
dS_t=\sigma_{\mathrm{loc}}(t,S_t)S_t\,d\widetilde{W}_t,\qquad \sigma_{\mathrm{loc}}(t,s):=\sigma\big(t,\psi(t,s)\big).
\end{equation*}
\end{prop}

\begin{proof}
By Proposition \ref{prop:SDE} (iii), $x\mapsto S_0\Lambda(t,x)$ is strictly increasing and continuous, so $X_t=\psi(t,S_t)$, and the claim follows from \eqref{eq:SDE}.
\end{proof}

Thus the limiting model is a local volatility model in the sense of Dupire \cite{Dupire1994} and Derman and Kani \cite{DermanKani1994}, in which $X$ is the coordinate with unit diffusion coefficient.
The following proposition identifies the class of limiting models within the local volatility models. It is a consequence of Widder's representation of the positive solutions of the heat equation.

\begin{prop}\label{prop:widder}
Let $b\in C^{0,1}([0,\infty)\times\mathbb{R})$ and let $F\in C^{1,2}([0,\infty)\times\mathbb{R})$ be positive with $F(0,0)=1$ and
\begin{equation}\label{eq:backward}
\partial_tF+b\,\partial_xF+\tfrac12\partial_{xx}F=0\quad\text{on }[0,\infty)\times\mathbb{R},
\end{equation}
so that $S_t=S_0F(t,X_t)$ is a local martingale when $dX_t=b(t,X_t)\,dt+d\widetilde{W}_t$, $X_0=0$.
Suppose that $b=\partial_x\ln h$ for a positive $h\in C^{1,2}([0,\infty)\times\mathbb{R})$ with $\partial_th+\frac12\partial_{xx}h=0$.
Then there exist probability measures $\nu_q$ and $\nu_\alpha$ on $\mathbb{R}$ with $\int e^{c|\vartheta|}\nu_\bullet(d\vartheta)<\infty$ for all $c>0$, $\bullet\in\{q,\alpha\}$, such that
\begin{equation*}
h=h(0,0)H_q,\qquad b=m_q,\qquad F=\Lambda=\frac{H_\alpha}{H_q}.
\end{equation*}
Conversely, every pair $(\nu_q,\nu_\alpha)$ satisfying the assumption of Proposition \ref{prop:SDE} gives rise to such $(b,F)$ with $h=H_q$.
\end{prop}

\begin{proof}
Put $v(y,s):=h(-2s,y)$ for $s<0$. Then $\partial_sv=\partial_{yy}v$ on $(-\infty,0)\times\mathbb{R}$ and $v>0$. By Widder's theorem (\cite{Widder1963}, Theorem 8.1), there exists a non-negative measure $\tilde\nu_q$ on $\mathbb{R}$ such that
$v(y,s)=\int e^{\vartheta y+s\vartheta^2}\tilde\nu_q(d\vartheta)$, that is, $h(t,x)=\int e^{\vartheta x-\vartheta^2t/2}\tilde\nu_q(d\vartheta)$ for $t>0$.
Letting $t\downarrow0$ and using the monotone convergence theorem, we see that the representation holds also for $t=0$, and in particular $\int e^{\vartheta x}\tilde\nu_q(d\vartheta)=h(0,x)<\infty$ for all $x\in\mathbb{R}$.
Next, $k:=Fh$ is positive, and \eqref{eq:backward} together with $\partial_th+\frac12\partial_{xx}h=0$ and $b=\partial_xh/h$ gives
\begin{equation*}
\partial_tk+\tfrac12\partial_{xx}k=h\big(\partial_tF+b\,\partial_xF+\tfrac12\partial_{xx}F\big)+F\big(\partial_th+\tfrac12\partial_{xx}h\big)=0.
\end{equation*}
Applying Widder's theorem to $k$ in the same way, we obtain a non-negative measure $\tilde\nu_\alpha$ with $k(t,x)=\int e^{\vartheta x-\vartheta^2t/2}\tilde\nu_\alpha(d\vartheta)$.
Since $\tilde\nu_q(\mathbb{R})=h(0,0)$ and $\tilde\nu_\alpha(\mathbb{R})=k(0,0)=F(0,0)h(0,0)=h(0,0)$, the measures $\nu_\bullet:=\tilde\nu_\bullet/h(0,0)$ are probability measures with the stated integrability, and $F=k/h=H_\alpha/H_q$, $b=\partial_x\ln H_q=m_q$.
The converse is Proposition \ref{prop:SDE}.
\end{proof}

By the Cole--Hopf transformation, the condition on $b$ in Proposition \ref{prop:widder} says that $b$ is a global solution on $[0,\infty)\times\mathbb{R}$ of the backward Burgers equation $\partial_tb+b\,\partial_xb+\frac12\partial_{xx}b=0$ which is the logarithmic derivative of a positive function.
Hence the limiting models form a thin subclass of the local volatility models: they are parametrized by two probability measures on $\mathbb{R}$ rather than by a function $\sigma_{\mathrm{loc}}$ of two variables.
For instance, a local volatility model in which the stock price reaches $0$ with positive probability, such as the constant elasticity of variance model with absorption at $0$, does not belong to this class, since $\Lambda>0$ and $X$ does not explode.
The construction of driftless diffusions as ratios of solutions of linear parabolic equations was also used by Carr, Laurence and Wang \cite{CLW2006}; Proposition \ref{prop:widder} shows that the P\'olya type trees lead to the subclass obtained from positive solutions of the heat equation on the whole half-plane, and that this subclass is parametrized by pairs of priors.
The lognormal-mixture local volatility models of Brigo and Mercurio \cite{BrigoMercurio2002} are of a related nature.

Although the class is thin as a family of dynamics, it is rich enough to reproduce any smile of a single maturity.

\begin{prop}\label{prop:dense}
Let $T>0$, let $S_0=1$, and let $\rho$ be a probability measure on $(0,\infty)$ with $\int\ell\,\rho(d\ell)=1$. Then there exist sequences $(\nu^{(m)}_q)$ and $(\nu^{(m)}_\alpha)$ of probability measures with finite supports, such that $\nu^{(m)}_\alpha$ dominates $\nu^{(m)}_q$ in the likelihood-ratio order, and
\begin{equation*}
\lim_{m\to\infty}\sup_{K\ge0}\Big|C_m(K)-\int_{(0,\infty)}(\ell-K)_+\rho(d\ell)\Big|=0,
\end{equation*}
where $C_m(K)$ denotes the limiting call price \eqref{eq:limit_price} with $G(s)=(s-K)_+$ for the pair $(\nu^{(m)}_q,\nu^{(m)}_\alpha)$.
\end{prop}

\begin{proof}
Let $G_\rho$ be the quantile function of $\rho$, let $U$ be uniformly distributed on $(0,1)$, and put $L:=G_\rho(U)$, so that $L\sim\rho$.
For $m\in\mathbb{N}$, let $J_m:=\lceil 2^mU\rceil\in\{1,\dots,2^m\}$, and let $\ell^{(m)}_i:=2^m\int_{(i-1)2^{-m}}^{i2^{-m}}G_\rho(u)\,du$, so that $L_m:=\ell^{(m)}_{J_m}=\mathbb{E}[L\,|\,J_m]$.
Since $G_\rho$ is non-decreasing, $\ell^{(m)}_i$ is non-decreasing in $i$, and $\mathbb{E}[L_m]=1$. By the martingale convergence theorem, $\mathbb{E}|L_m-L|\to0$.

Fix $m$, let $D>0$, and put $\vartheta_i:=iD$,
\begin{equation*}
\nu_q:=\sum_{i=1}^{2^m}2^{-m}\delta_{\vartheta_i},\qquad \nu_\alpha:=\sum_{i=1}^{2^m}2^{-m}\ell^{(m)}_i\delta_{\vartheta_i}.
\end{equation*}
Then $\nu_\alpha$ is a probability measure dominating $\nu_q$ in the likelihood-ratio order, and $d\nu_\alpha/d\nu_q(\vartheta_i)=\ell^{(m)}_i$.
By Proposition \ref{prop:terminal}, we may realize $X_T=\vartheta_{J_m}T+\sqrt TZ$ with $Z\sim N(0,1)$ independent of $U$. For $i\neq j$,
\begin{equation*}
\frac{e^{\vartheta_iX_T-\vartheta_i^2T/2}}{e^{\vartheta_jX_T-\vartheta_j^2T/2}}=\exp\Big(-\frac{(\vartheta_i-\vartheta_j)^2T}{2}+(\vartheta_i-\vartheta_j)\sqrt TZ\Big)\quad\text{on }\{J_m=j\},
\end{equation*}
which tends to $0$ as $D\to\infty$ almost surely, since $|\vartheta_i-\vartheta_j|\ge D$. Hence $\Lambda(T,X_T)\to\ell^{(m)}_{J_m}=L_m$ almost surely as $D\to\infty$. Since $0<\Lambda(T,X_T)\le\max_i\ell^{(m)}_i$, the convergence also holds in $L^1$, and we can choose $D=D_m$ with $\mathbb{E}|\Lambda(T,X_T)-L_m|\le2^{-m}$.
Denote the corresponding pair by $(\nu^{(m)}_q,\nu^{(m)}_\alpha)$. By Theorem \ref{thm:limit_price}, $C_m(K)=\mathbb{E}[(\Lambda(T,X_T)-K)_+]$, and since $s\mapsto(s-K)_+$ is $1$-Lipschitz,
\begin{equation*}
\sup_{K\ge0}\Big|C_m(K)-\mathbb{E}[(L-K)_+]\Big|\le\mathbb{E}|\Lambda(T,X_T)-L_m|+\mathbb{E}|L_m-L|\longrightarrow0.
\end{equation*}
\end{proof}

In the reading of Proposition \ref{prop:fundamental}, the construction takes a fundamental with finitely many values whose news are easily distinguished, and assigns to them the fundamental values $\ell^{(m)}_i$.
In particular, the downward-sloping skew observed in equity markets can be reproduced at any single maturity.
The approximation cannot be replaced by an exact representation in general: under the assumption of Proposition \ref{prop:localvol}, $\Lambda(T,\cdot)$ is smooth and strictly increasing, so that $S_T$ has a continuous and positive density on an open interval, and laws with atoms are attained only in the limit.
In the Takaoka case $\nu_q=\delta_0$, on the other hand, $\ln S_T=\ln S_0+\ln H_\alpha(T,X_T)$ is a convex function (by H\"older's inequality) of the Gaussian variable $X_T$, which restricts the attainable laws; a non-degenerate $\nu_q$ is essential for Proposition \ref{prop:dense}.

The situation is different for the whole term structure, since one pair of priors determines all maturities simultaneously. Here learning imposes a constraint, as the following proposition shows; we regard $(\nu_q,\nu_\alpha)$ as fixed and consider the model of Proposition \ref{prop:SDE} for all maturities $T>0$.

\begin{prop}\label{prop:saturation}
Under the assumptions of Proposition \ref{prop:fundamental}, let $\Sigma_{\mathrm{ATM}}(T)$ be the at-the-money implied total volatility of maturity $T$, i.e., the unique $\Sigma\ge0$ with $\mathbb{E}^{\mathbb{Q}}[(S_T-S_0)_+]=S_0\big(2\Phi(\Sigma/2)-1\big)$. Then
\begin{equation*}
\lim_{T\to\infty}\Sigma_{\mathrm{ATM}}(T)=2\,\Phi^{-1}\Big(\frac{1+c_\infty}{2}\Big)<\infty,\quad c_\infty:=\mathbb{E}^{\mathbb{Q}}\big[(g(\vartheta)-1)_+\big]<1.
\end{equation*}
In particular, the at-the-money implied volatility $\Sigma_{\mathrm{ATM}}(T)/\sqrt T$ tends to $0$ as $T\to\infty$.
\end{prop}

\begin{proof}
By Proposition \ref{prop:fundamental}, $S_T\to S_0g(\vartheta)$ in $L^1(\mathbb{Q})$, so $\mathbb{E}^{\mathbb{Q}}[(S_T-S_0)_+]\to S_0c_\infty$. Since $\mathbb{E}^{\mathbb{Q}}[g(\vartheta)]=1$, we have $c_\infty=1-\mathbb{E}^{\mathbb{Q}}[\min(g(\vartheta),1)]$, which is strictly less than $1$, and the claim follows from the continuity and strict monotonicity of $\Sigma\mapsto2\Phi(\Sigma/2)-1$.
\end{proof}

Since the total implied variance observed in markets grows roughly linearly in the maturity, a single pair of priors cannot describe the whole term structure: the uncertainty that generates the volatility is eventually resolved. This is the price paid for the learning interpretation, and it suggests the extensions discussed in Section \ref{sec:4}.

\subsection{Functional convergence and path-dependent claims}\label{sec:3.func}

In this subsection we strengthen Theorem \ref{thm:limit_price} from the convergence of terminal laws to the functional convergence of the processes, which yields the convergence of the prices of path-dependent claims computed on the trees. To keep the presentation streamlined, the technical proofs of Lemma \ref{lem:S_at_zero}, Theorem \ref{thm:functional}, and Corollary \ref{cor:barrier} are deferred to Appendix \ref{app:proofs}.

We extend the discrete processes to $[0,T]$ as right-continuous step functions,
\begin{equation*}
X^{(n)}_t:=X^{(n)}_{t_j},\qquad S^{(n)}_t:=S^{(n)}_{t_j},\qquad t\in[t_j,t_{j+1}),\quad j=0,1,\dots,n-1,
\end{equation*}
and we regard $(X^{(n)},S^{(n)})$ as a random element of the Skorokhod space $D([0,T];\mathbb{R}^2)$.
As in Proposition \ref{prop:SDE}, let $X_t:=B_t+\vartheta t$, where $B$ is a standard Brownian motion and $\vartheta\sim\nu_q$ is independent of $B$, under a probability measure $\mathbb{Q}$, and let $(\mathcal{F}^X_t)$ be the filtration generated by $X$.

\begin{prop}\label{prop:X_functional}
Under Assumption \ref{ass:weak}, the law of $X^{(n)}$ under $\mathbb{Q}_n$ converges weakly to the law of $X$ in $D([0,T];\mathbb{R})$.
\end{prop}

\begin{proof}
For $|\vartheta|\le1/h_n$, let $X^{(n),\vartheta}$ be the scaled random walk whose increments are i.i.d.\ and take the values $\pm h_n$ with probabilities $(1\pm\vartheta h_n)/2$, and let $\phi_n(\vartheta):=\mathbb{E}[\Psi(X^{(n),\vartheta})]$ for a bounded continuous function $\Psi$ on $D([0,T];\mathbb{R})$.
We first show that $\phi_n(\vartheta_n)\to\phi(\vartheta):=\mathbb{E}[\Psi(B+\vartheta\,\cdot)]$ whenever $\vartheta_n\to\vartheta$.
The process $M^{(n)}_t:=X^{(n),\vartheta_n}_t-\vartheta_n\Delta_n\lfloor t/\Delta_n\rfloor$ is a martingale with jumps bounded by $2h_n$ and with predictable quadratic variation $\Delta_n\lfloor t/\Delta_n\rfloor(1-\vartheta_n^2\Delta_n)\to t$. By the martingale central limit theorem (see Ethier and Kurtz \cite{EthierKurtz}, Chapter 7, Theorem 1.4), $M^{(n)}$ converges in law to $B$ in $D([0,T];\mathbb{R})$. Since $\vartheta_n\Delta_n\lfloor t/\Delta_n\rfloor\to\vartheta t$ uniformly on $[0,T]$, the claim follows.
By the de Finetti representation \eqref{eq:pathprob}, $\mathbb{E}^{\mathbb{Q}_n}[\Psi(X^{(n)})]=\int\phi_n\,d\nu^{(n)}_q$. Let $\Theta_n\sim\nu^{(n)}_q$ and $\Theta\sim\nu_q$ be the Skorokhod coupling used in the proof of Proposition \ref{prop:lattice}. Then $\phi_n(\Theta_n)\to\phi(\Theta)$ almost surely, and by bounded convergence $\mathbb{E}^{\mathbb{Q}_n}[\Psi(X^{(n)})]=\mathbb{E}[\phi_n(\Theta_n)]\to\mathbb{E}[\phi(\Theta)]=\mathbb{E}^{\mathbb{Q}}[\Psi(X)]$.
\end{proof}

Proposition \ref{prop:terminal} is the one-dimensional marginal of Proposition \ref{prop:X_functional} at time $T$.
To pass from $X^{(n)}$ to the stock price $S^{(n)}$, we must handle the behaviour near $t=0$, where the lattice approximation in Proposition \ref{prop:lattice} is not uniform. The key observation is that the limiting likelihood ratio $\Lambda(t,X_t)$ is a backward martingale as $t\downarrow 0$, which is trivial at $t=0+$ by Blumenthal's zero-one law.

\begin{lem}\label{lem:S_at_zero}
Under Assumption \ref{ass:weak}, put $S_t:=S_0\Lambda(t,X_t)$ for $t\in(0,T]$, and let the process take the value $S_0$ at $t=0$. Then $(S_t)_{t\in[0,T]}$ is a positive $(\mathcal{F}^X_t)$-martingale under $\mathbb{Q}$ with continuous paths, and $S_t/S_0=d\mathbb{Q}^\alpha/d\mathbb{Q}|_{\mathcal{F}^X_t}$ for $t\in(0,T]$, where under $\mathbb{Q}^\alpha$ the process $X$ is a Brownian motion with a random drift distributed as $\nu_\alpha$.
\end{lem}

Combining the uniform lattice convergence on $[\delta, T]$ (Proposition \ref{prop:lattice}) with Doob's maximal inequality on $[0, \delta]$ and Lemma \ref{lem:S_at_zero}, we obtain functional convergence on the entire interval $[0,T]$.

\begin{thm}\label{thm:functional}
Under Assumption \ref{ass:weak}, the law of $(X^{(n)},S^{(n)})$ under $\mathbb{Q}_n$ converges weakly to the law of $(X,S)$ under $\mathbb{Q}$ in $D([0,T];\mathbb{R}^2)$. Moreover, there exist random elements $(\tilde X^{(n)},\tilde S^{(n)})$ and $(\tilde X,\tilde S)$ on a common probability space, with the laws of $(X^{(n)},S^{(n)})$ and $(X,S)$, respectively, such that
\begin{equation}\label{eq:uniform_conv}
\sup_{t\in[0,T]}\Big(\big|\tilde X^{(n)}_t-\tilde X_t\big|+\big|\tilde S^{(n)}_t-\tilde S_t\big|\Big)\longrightarrow0\quad\text{in probability}.
\end{equation}
\end{thm}

\begin{cor}\label{cor:pathdep}
Suppose Assumption \ref{ass:weak} holds. Let $\Psi:D([0,T];\mathbb{R}^2)\to\mathbb{R}$ be measurable and continuous at almost every path of $(X,S)$ under $\mathbb{Q}$, and suppose that there exist $C>0$ and a finite measure $\mu$ on $[0,T]$ such that $|\Psi(x,s)|\le C\big(1+\int_{[0,T]}|s(t)|\,\mu(dt)\big)$. Then
\begin{equation*}
\lim_{n\to\infty}\mathbb{E}^{\mathbb{Q}_n}\big[\Psi(X^{(n)},S^{(n)})\big]=\mathbb{E}^{\mathbb{Q}}\big[\Psi(X,S)\big].
\end{equation*}
More generally, the same holds for measurable $\Psi_n$ satisfying the same bound, provided that $\Psi_n(x_n,s_n)\to\Psi(x,s)$ whenever $(x_n,s_n)\to(x,s)$ uniformly and $(x,s)$ lies outside a $\mathbb{Q}$-null set of paths of $(X,S)$.
\end{cor}

\begin{proof}
By Theorem \ref{thm:functional}, $\Psi_n(\tilde X^{(n)},\tilde S^{(n)})\to\Psi(\tilde X,\tilde S)$ in probability. The non-negative random variables $Y_n:=\int\tilde S^{(n)}_t\,\mu(dt)$ converge in probability to $Y:=\int\tilde S_t\,\mu(dt)$, and $\mathbb{E}[Y_n]=S_0\mu([0,T])=\mathbb{E}[Y]$ by the martingale property and Fubini's theorem. Hence $(Y_n)$ is uniformly integrable, and so is $(\Psi_n(\tilde X^{(n)},\tilde S^{(n)}))$, which implies the convergence of the expectations.
\end{proof}

Corollary \ref{cor:pathdep} covers, for instance, Asian options with $\Psi(x,s)=G\big(\frac1T\int_0^Ts(t)\,dt\big)$ and barrier options with a payoff of linear growth in $s(T)$; lookback options are not covered, since the uniform integrability of $\sup_tS^{(n)}_t$ requires an additional integrability condition. For barrier options, the continuity condition holds both for barriers on the lattice variable $X$ and for constant barriers on the stock price $S$.

\begin{cor}\label{cor:barrier}
Suppose Assumption \ref{ass:weak} holds, and let $G:[0,\infty)\to\mathbb{R}$ be continuous with $|G(s)|\le C_G(1+s)$.
\begin{enumerate}[(i)]
\item Let $\beta>0$ and $b_n:=\lceil\beta/h_n\rceil$. Then the prices of Example \ref{ex:barrier} with $T$ replaced by $n$, $b=b_n$ and $F(k)=G(s^{(n)}(k,n-k))$ converge:
\begin{equation}\label{eq:barrier_limit}
\begin{split}
&\lim_{n\to\infty}\mathbb{E}^{\mathbb{Q}_n}\Big[G(S^{(n)}_T)\,1_{\{\max_{j\le n}(R_j-W_j)<b_n\}}\Big]\\
&\quad=\mathbb{E}^{\mathbb{Q}}\Big[G(S_T)\,1_{\{\max_{t\le T}X_t<\beta\}}\Big]\\
&\quad=\int_{-\infty}^\beta G\big(S_0\Lambda(T,x)\big)\big(\varphi_T(x)-\varphi_T(x-2\beta)\big)H_q(T,x)\,dx.
\end{split}
\end{equation}
\item Suppose, in addition, the assumptions of Proposition \ref{prop:localvol}, and let $B>S_0$. Then
\begin{equation*}
\begin{split}
&\lim_{n\to\infty}\mathbb{E}^{\mathbb{Q}_n}\Big[G(S^{(n)}_T)\,1_{\{\max_{t\le T}S^{(n)}_t<B\}}\Big]\\
&\quad=\mathbb{E}^{\mathbb{Q}}\Big[G(S_T)\,1_{\{\max_{t\le T}S_t<B\}}\Big].
\end{split}
\end{equation*}
\end{enumerate}
\end{cor}

The second expression in \eqref{eq:barrier_limit} is the continuous counterpart of Example \ref{ex:barrier}: the reflected binomial count $\binom{T}{k}-\binom{T}{k-b}$ becomes $\varphi_T(x)-\varphi_T(x-2\beta)$, and the moments of $\mu_q$ become $H_q(T,x)$. The barrier on the lattice variable corresponds to the time-dependent barrier $S_0\Lambda(t,\beta)$ on the stock price.
The same results hold under $\mathbb{Q}^\alpha_n$ and $\mathbb{Q}^\alpha$, with $\nu_\alpha$ in place of $\nu_q$, by the same proofs.
We do not discuss the convergence of the hedging ratios, which requires different estimates.

We summarize the features of the model in comparison with other models of the smile.
The call prices are given in closed form up to a one-dimensional root finding (Corollary \ref{cor:call}), and the absence of arbitrage holds by construction.
The discrete model is not merely a recombining approximation, which exists for every one-dimensional diffusion \cite{NelsonRamaswamy1990}: each tree is itself a complete and arbitrage-free model, the prices of path-dependent claims separate into a lattice-path count and moments of the priors (Proposition \ref{prop:factor}) and converge to those of the limiting model (Corollaries \ref{cor:pathdep} and \ref{cor:barrier}), and the trees are exactly the implied binomial trees which are consistent across all maturities (Proposition \ref{prop:implied}).
On the other hand, the model shares the known limitations of local volatility models concerning the dynamics of the smile (see Hagan et al.\ \cite{HKLW2002}): the volatility is a deterministic function of the spot, so that the model does not carry a volatility risk of its own.

\section{Concluding Remarks}\label{sec:4}
In this paper, we introduced a state-dependent binomial model in which parameter uncertainty is resolved through a generalized P\'olya urn scheme. By reducing the recombination and exchangeability conditions to Hausdorff's moment problem, we showed that the transition probabilities are Bayesian predictive probabilities and that the stock price is the likelihood ratio between two de Finetti mixtures. As a consequence, the prices of path-dependent claims separate into a lattice-path count and moments of the priors, and the trees are exactly the implied binomial trees which are consistent across all maturities.

In the scaling limit, the latent variable of the urn becomes a random drift of the driving Brownian motion, and the option prices converge to the generalized Black-Scholes formula \eqref{eq:limit_price}--\eqref{eq:call_limit}. The convergence holds in the Skorokhod space, and the prices of path-dependent claims computed on the trees converge to those of the limiting model. The limiting model is a complete local volatility model whose volatility is the difference between two posterior means of the unknown drift, and whose market price of risk is the difference between the posterior means under the physical and the risk-neutral priors. It admits an interpretation in which the stock price is the risk-neutral expectation of an unobservable fundamental value given the flow of information, and it contains the complete-market generalization of the Black-Scholes model by Takaoka \cite{Takaoka2006} as the special case $\nu_q=\delta_0$. By Widder's theorem, the limiting models are exactly the local volatility models whose drift in the unit-diffusion coordinate is the logarithmic derivative of a positive space-time harmonic function. This class approximates every smile of a single maturity, while the volatility generated by learning a constant fundamental vanishes at long maturities.

Several questions remain. First, we have not discussed the convergence of the hedging ratios and of the prices of lookback options, which require estimates beyond weak convergence.
Second, Proposition \ref{prop:dense} concerns a single maturity. It would be interesting to characterize the families of terminal laws over several maturities, equivalently the implied volatility surfaces, attainable by one pair $(\nu_q,\nu_\alpha)$, and to calibrate the priors to market data.
Third, the trees of this paper are defined on the whole lattice $\mathbb{Z}_+^2$, which is the reason why de Finetti mixtures, and in the limit Brownian motions with a random drift, appear. Trees defined only up to a fixed horizon lead to finite exchangeable sequences, and we expect that their scaling limits are related to Brownian bridges and to the information-based models of Brody, Hughston and Macrina \cite{BHM2008}, for which a single maturity can be fitted exactly.
Fourth, and most importantly, the model should be extended towards stochastic volatility. By Proposition \ref{prop:saturation}, the volatility generated by learning a constant fundamental eventually vanishes. A natural remedy is to let the fundamental change over time, e.g., through a regime-switching drift as in the learning model of Veronesi \cite{Veronesi1999}, or, at the discrete level, through a P\'olya urn with forgetting, in which old draws are discounted. Learning then never ends, and the volatility becomes a function of the whole posterior distribution rather than of $(t,S_t)$; the model can be expected to remain complete, but it becomes a path-dependent volatility model in the spirit of Hobson and Rogers \cite{HobsonRogers1998}. Adding a second, independent information process would further lead to a genuinely incomplete stochastic volatility model. These extensions are left for future research.

\appendix
\section{Technical Proofs for Functional Convergence}\label{app:proofs}

\begin{proof}[Proof of Lemma \ref{lem:S_at_zero}]
Let $\mathbb{W}$ be the Wiener measure on $C([0,T];\mathbb{R})$. By Girsanov's theorem and Fubini's theorem, the law of $(X_s)_{s\le t}$ under the prior $\nu_\bullet$ has the density $H_\bullet(t,X_t)$ with respect to $\mathbb{W}$ on $\mathcal{F}^X_t$ for $t\in(0,T]$, and this density is finite and positive. Hence $\Lambda(t,X_t)=d\mathbb{Q}^\alpha/d\mathbb{Q}|_{\mathcal{F}^X_t}$, and $(\Lambda(t,X_t))_{t\in(0,T]}$ is a $\mathbb{Q}$-martingale with $\Lambda(t,X_t)=\mathbb{E}^{\mathbb{Q}}[\Lambda(T,X_T)|\mathcal{F}^X_t]$. Its paths are continuous on $(0,T]$ since $\Lambda$ is continuous on $(0,\infty)\times\mathbb{R}$.
Let $A\in\mathcal{F}^X_{0+}:=\bigcap_{t>0}\mathcal{F}^X_t$. For each fixed $\vartheta$, the law of $X$ given $\vartheta$ is equivalent to $\mathbb{W}$ on every $\mathcal{F}^X_t$, and Blumenthal's zero-one law gives $\mathbb{Q}(A\,|\,\vartheta)=\mathbb{W}(A)\in\{0,1\}$. Hence $\mathbb{Q}(A)=\mathbb{Q}^\alpha(A)=\mathbb{W}(A)$, and $d\mathbb{Q}^\alpha/d\mathbb{Q}|_{\mathcal{F}^X_{0+}}=1$. By the convergence theorem for backward martingales, $\Lambda(t,X_t)\to\mathbb{E}^{\mathbb{Q}}[\Lambda(T,X_T)|\mathcal{F}^X_{0+}]=1$ almost surely and in $L^1(\mathbb{Q})$ as $t\downarrow0$ (see Revuz and Yor \cite{RevuzYor}). This proves the continuity at $t=0$ and the martingale property on $[0,T]$.
\end{proof}

\begin{proof}[Proof of Theorem \ref{thm:functional}]
For $y\in D([0,T];\mathbb{R})$ and $t\in[0,T]$, let $j:=\lfloor t/\Delta_n\rfloor\wedge n$ and define $\Gamma_n(y)(t):=s^{(n)}(k,j-k)$ if $y(t)=x_{j,k}$ for some $0\le k\le j$, and $\Gamma_n(y)(t):=S_0$ otherwise. Then $S^{(n)}=\Gamma_n(X^{(n)})$.
By Proposition \ref{prop:X_functional} and Skorokhod's representation theorem, there exist $\tilde X^{(n)}$ and $\tilde X$ with the laws of $X^{(n)}$ and $X$ such that $\tilde X^{(n)}\to\tilde X$ almost surely in $D([0,T];\mathbb{R})$; since $\tilde X$ is continuous, the convergence is uniform on $[0,T]$. Put $\tilde S^{(n)}:=\Gamma_n(\tilde X^{(n)})$, and let $\tilde S_t:=S_0\Lambda(t,\tilde X_t)$ for $t>0$ with the value $S_0$ at $t=0$.

\emph{Step 1: away from $t=0$.} Fix $\delta\in(0,T)$, and let $M$ be an integer with $M\ge\sup_{t\le T}|\tilde X_t|+1$, which is finite almost surely. For $t\in[\delta,T]$ and large $n$, we have $t_j\ge\delta/2$ and $|\tilde X^{(n)}_t|\le M$, so that
\begin{equation*}
\begin{split}
\big|\tilde S^{(n)}_t-\tilde S_t\big|&\le\sup_{(j,k)\in\mathcal{K}_n(\delta/2,M)}\big|s^{(n)}(k,j-k)-S_0\Lambda(t_j,x_{j,k})\big|\\
&\quad+S_0\big|\Lambda(t_j,\tilde X^{(n)}_t)-\Lambda(t,\tilde X_t)\big|.
\end{split}
\end{equation*}
The first term tends to $0$ by Proposition \ref{prop:lattice}, and the second term tends to $0$ uniformly in $t\in[\delta,T]$ by the uniform continuity of $\Lambda$ on $[\delta/2,T]\times[-M,M]$, since $|t_j-t|\le\Delta_n$ and $\tilde X^{(n)}\to\tilde X$ uniformly. Hence $\sup_{t\in[\delta,T]}|\tilde S^{(n)}_t-\tilde S_t|\to0$ almost surely. In particular, $\tilde S^{(n)}_\delta\to\tilde S_\delta$ almost surely, and since $\mathbb{E}[\tilde S^{(n)}_\delta]=\mathbb{E}[\tilde S_\delta]=S_0$ by the martingale property and Lemma \ref{lem:S_at_zero}, the convergence also holds in $L^1$ (see Billingsley \cite{Billingsley}).

\emph{Step 2: near $t=0$.} Since $S^{(n)}$ is a $\mathbb{Q}_n$-martingale, $|S^{(n)}_{t_j}-S_0|$ is a submartingale, and Doob's maximal inequality gives, for $\varepsilon>0$,
\begin{equation*}
\mathbb{P}\Big(\sup_{t\le\delta}\big|\tilde S^{(n)}_t-S_0\big|>\varepsilon\Big)\le\frac{\mathbb{E}\big|\tilde S^{(n)}_\delta-S_0\big|}{\varepsilon}\longrightarrow\frac{\mathbb{E}\big|\tilde S_\delta-S_0\big|}{\varepsilon}\qquad(n\to\infty).
\end{equation*}
By Lemma \ref{lem:S_at_zero}, the same bound holds for $\tilde S$, and $\mathbb{E}|\tilde S_\delta-S_0|\to0$ as $\delta\downarrow0$.

Combining the two steps, for every $\varepsilon>0$ and $\delta\in(0,T)$,
\begin{equation*}
\limsup_{n\to\infty}\mathbb{P}\Big(\sup_{t\le T}\big|\tilde S^{(n)}_t-\tilde S_t\big|>3\varepsilon\Big)\le\frac{2\,\mathbb{E}\big|\tilde S_\delta-S_0\big|}{\varepsilon},
\end{equation*}
and letting $\delta\downarrow0$ we obtain \eqref{eq:uniform_conv}. Since uniform convergence implies convergence in the Skorokhod topology, the weak convergence follows.
\end{proof}

\begin{proof}[Proof of Corollary \ref{cor:barrier}]
(i) We apply Corollary \ref{cor:pathdep} with
\begin{equation*}
\begin{split}
\Psi_n(x,s)&:=G(s(T))1_{\{\sup_{t\le T}x(t)<h_nb_n\}},\\
\Psi(x,s)&:=G(s(T))1_{\{\sup_{t\le T}x(t)<\beta\}}.
\end{split}
\end{equation*}
Since $h_nb_n\to\beta$, we have $\Psi_n(x_n,s_n)\to\Psi(x,s)$ whenever $(x_n,s_n)\to(x,s)$ uniformly, $x$ is continuous and $\sup_{t\le T}x(t)\neq\beta$. Conditionally on $\vartheta$, the maximum of the Brownian motion with drift $X$ has a continuous distribution, so that $\mathbb{Q}(\max_{t\le T}X_t=\beta)=0$. This proves the first equality.
For the second, recall that, for a Brownian motion with drift $\vartheta$, the reflection principle and Girsanov's theorem give
\begin{equation*}
\begin{split}
&\mathbb{Q}\Big(X_T\in dx,\max_{t\le T}X_t<\beta\,\Big|\,\vartheta\Big)\\
&\quad=\big(\varphi_T(x)-\varphi_T(x-2\beta)\big)e^{\vartheta x-\vartheta^2T/2}dx,\qquad x<\beta.
\end{split}
\end{equation*}
Integrating with respect to $\nu_q(d\vartheta)$ yields \eqref{eq:barrier_limit}.

(ii) We apply Corollary \ref{cor:pathdep} with $\Psi(x,s):=G(s(T))1_{\{\sup_{t\le T}s(t)<B\}}$, which is continuous at every continuous path $s$ with $\sup_{t\le T}s(t)\neq B$. It remains to show that $\mathbb{Q}(\max_{t\le T}S_t=B)=0$.
By Proposition \ref{prop:SDE} (iii), $\Lambda$ is smooth with $\partial_x\Lambda=\sigma\Lambda>0$ on $(0,T]\times\mathbb{R}$, and the implicit function theorem shows that $\psi_B(t):=\psi(t,B)$ (where $\psi(t,\cdot)$ is the inverse function from Proposition \ref{prop:localvol}) is continuously differentiable on the open set of $t\in(0,T]$ for which $B$ lies in the range of $S_0\Lambda(t,\cdot)$; there $\{S_t\ge B\}=\{X_t\ge\psi_B(t)\}$.
Let $\tau:=\inf\{t>0:S_t\ge B\}$. Since $S$ is continuous with $S_0<B$, we have $\tau>0$ almost surely.
On $\{\tau<T\}$, conditionally on $\vartheta$, the strong Markov property and the law of the iterated logarithm for $X_{\tau+h}-X_\tau$ show that $X_{\tau+h}>\psi_B(\tau+h)$ for some arbitrarily small $h>0$, since $\psi_B$ is Lipschitz near $\tau$; hence $\max_{t\le T}S_t>B$ almost surely on $\{\tau<T\}$.
On $\{\tau\ge T\}$, $\max_{t\le T}S_t=B$ implies $S_T=B$, which has probability $0$ since $X_T$ has a density and $\Lambda(T,\cdot)$ is strictly increasing.
\end{proof}


\begin{thebibliography}{99}

\bibitem{Akhiezer}
N. I. Akhiezer: {\it The Classical Moment Problem and Some Related Questions in Analysis}, Hafner Publishing Co., New York, 1965.

\bibitem{Aldous1985}
D. J. Aldous: {\it Exchangeability and related topics}, in \'Ecole d'\'Et\'e de Probabilit\'es de Saint-Flour XIII---1983, Lecture Notes in Mathematics {\bf 1117}, Springer, Berlin, Heidelberg, 1985, pp. 1-198.

\bibitem{AHS2003}
E. W. Anderson, L. P. Hansen and T. J. Sargent: {\it A quartet of semigroups for model specification, robustness, prices of risk, and model detection}, Journal of the European Economic Association {\bf 1} (2003), pp. 68-123.

\bibitem{BrigoMercurio2002}
D. Brigo and F. Mercurio: {\it Lognormal-mixture dynamics and calibration to market volatility smiles}, International Journal of Theoretical and Applied Finance {\bf 5} (2002), pp. 427-446.

\bibitem{BHM2008}
D. C. Brody, L. P. Hughston and A. Macrina: {\it Information-based asset pricing}, International Journal of Theoretical and Applied Finance {\bf 11} (2008), pp. 107-142.

\bibitem{Billingsley}
P. Billingsley: {\it Convergence of Probability Measures}, 2nd ed., John Wiley \& Sons, New York, 1999.

\bibitem{CLW2006}
P. Carr, P. Laurence and T.-H. Wang: {\it Generating integrable one dimensional driftless diffusions}, Comptes Rendus Math\'ematique. Acad\'emie des Sciences. Paris {\bf 343} (2006), pp. 393-398.

\bibitem{CRR}
J. C. Cox, S. A. Ross and M. Rubinstein: {\it Option pricing: a simplified approach}, J. Fin. Econ. {\bf 7} (1979), pp. 229-263.

\bibitem{DavidVeronesi2000}
A. David and P. Veronesi: {\it Option prices with uncertain fundamentals: theory and evidence on the dynamics of implied volatilities}, CRSP Working Paper No. 485, University of Chicago, 2000.

\bibitem{DermanKani1994}
E. Derman and I. Kani: {\it Riding on a smile}, Risk {\bf 7} (1994), no. 2, pp. 32-39.

\bibitem{DiaconisFreedman1980}
P. Diaconis and D. Freedman: {\it Finite exchangeable sequences}, Annals of Probability {\bf 8} (1980), pp. 745-764.

\bibitem{Dupire1994}
B. Dupire: {\it Pricing with a smile}, Risk {\bf 7} (1994), no. 1, pp. 18-20.

\bibitem{EthierKurtz}
S. N. Ethier and T. G. Kurtz: {\it Markov Processes: Characterization and Convergence}, John Wiley \& Sons, New York, 1986.

\bibitem{F}
W. Feller: {\it An Introduction to Probability Theory and Its Applications, Vol. II}, 2nd ed., John Wiley \& Sons, New York, 1971, pp. 224-228.

\bibitem{Frittelli2000}
M. Frittelli: {\it The minimal entropy martingale measure and the valuation problem in incomplete markets}, Mathematical Finance {\bf 10} (2000), pp. 39-59.

\bibitem{GuidolinTimmermann2003}
M. Guidolin and A. Timmermann: {\it Option prices under Bayesian learning: implied volatility dynamics and predictive densities}, Journal of Economic Dynamics and Control {\bf 27} (2003), pp. 717-769.

\bibitem{HKLW2002}
P. S. Hagan, D. Kumar, A. S. Lesniewski and D. E. Woodward: {\it Managing smile risk}, Wilmott Magazine, September 2002, pp. 84-108.

\bibitem{HS2001}
L. P. Hansen and T. J. Sargent: {\it Robust control and model uncertainty}, American Economic Review {\bf 91} (2001), pp. 60-66.

\bibitem{HobsonRogers1998}
D. G. Hobson and L. C. G. Rogers: {\it Complete models with stochastic volatility}, Mathematical Finance {\bf 8} (1998), pp. 27-48.

\bibitem{Jackwerth1997}
J. C. Jackwerth: {\it Generalized binomial trees}, Journal of Derivatives {\bf 5} (1997), no. 2, pp. 7-17.

\bibitem{KaratzasZhao}
I. Karatzas and X. Zhao: {\it Bayesian adaptive portfolio optimization}, in: E. Jouini, J. Cvitani\'c and M. Musiela (eds.), Option Pricing, Interest Rates and Risk Management, Cambridge University Press, Cambridge, 2001, pp. 632-669.

\bibitem{LiptserShiryaev}
R. S. Liptser and A. N. Shiryaev: {\it Statistics of Random Processes I: General Theory}, 2nd ed., Springer, Berlin, 2001.

\bibitem{NelsonRamaswamy1990}
D. B. Nelson and K. Ramaswamy: {\it Simple binomial processes as diffusion approximations in financial models}, Review of Financial Studies {\bf 3} (1990), pp. 393-430.

\bibitem{RevuzYor}
D. Revuz and M. Yor: {\it Continuous Martingales and Brownian Motion}, 3rd ed., Springer, Berlin, 1999.

\bibitem{Rubinstein1994}
M. Rubinstein: {\it Implied binomial trees}, Journal of Finance {\bf 49} (1994), pp. 771-818.

\bibitem{Shiryaev}
A. N. Shiryaev: {\it Essentials of Stochastic Finance: Facts, Models, Theory}, World Scientific, 1999.

\bibitem{ShohatTamarkin}
J. A. Shohat and J. D. Tamarkin: {\it The Problem of Moments}, Mathematical Surveys and Monographs, Vol. 1, American Mathematical Society, Providence, RI, 1943.

\bibitem{Takaoka2006}
K. Takaoka: {\it A Complete-Market Generalization of the Black-Scholes Model}, Asia-Pacific Financial Markets {\bf 11} (2004), pp. 431-444.

\bibitem{Takaoka2010}
K. Takaoka: {\it The instantaneous volatility and the implied volatility surface for a generalized Black-Scholes model}, Asia-Pacific Financial Markets {\bf 17} (2010), pp. 391-436.

\bibitem{Veronesi1999}
P. Veronesi: {\it Stock market overreaction to bad news in good times: a rational expectations equilibrium model}, Review of Financial Studies {\bf 12} (1999), pp. 975-1007.

\bibitem{Widder1963}
D. V. Widder: {\it The role of the Appell transformation in the theory of heat conduction}, Transactions of the American Mathematical Society {\bf 109} (1963), pp. 121-134.
\end{thebibliography}
\end{document}